\pdfoutput=1
\documentclass[floatfix,reprint,amsmath,amssymb,aps,prl,twocolumn,longbibliography]{revtex4-2}
\usepackage[american]{babel}
\usepackage{graphicx}
\usepackage{bm}
\usepackage[hidelinks]{hyperref}
\usepackage[capitalize]{cleveref}
\usepackage[nice]{nicefrac}
\usepackage{physics}
\usepackage{xcolor}
\usepackage{xspace}
\usepackage{mathtools} 
\usepackage[normalem]{ulem}
\hypersetup{colorlinks,bookmarksopen,bookmarksnumbered,
	citecolor=teal,
	linkcolor=teal,
	pdfstartview=false,
	urlcolor=teal}

\begin{document}

\date{\today }

\title{Continuous Thermal Evolution from Reweighted Minimally Entangled Typical Thermal States}

\author{Rafael D. Soares}
\affiliation{Max Planck Institute for the Physics of Complex Systems, N\"{o}thnitzer Stra{\ss}e 38, 01187 Dresden, Germany}

\author{Alexander Wietek}
\affiliation{Max Planck Institute for the Physics of Complex Systems, N\"{o}thnitzer Stra{\ss}e 38, 01187 Dresden, Germany}

\begin{abstract}
Tensor network methods are widely used to study the thermodynamic properties of quantum many-body systems. In particular, by performing imaginary-time evolution of product states, the minimally entangled typical thermal states (METTS) approach offers arguably optimal entanglement scaling, enabling simulations of highly entangled systems at large system sizes. However, this comes at the cost of stochastic sampling at each temperature of interest, whereas other approaches can cover a continuous temperature range within a single simulation. Here, we overcome this limitation by combining METTS sampling with the multistate Bennett acceptance ratio (MBAR), a generalization of multiple-histogram reweighting. By reweighting samples generated on a coarse temperature grid, we obtain thermal expectation values across a continuous temperature range and, notably, direct access to free energies and thermal entropies. We benchmark our method against analytically solvable models, exact diagonalization, and quantum Monte Carlo, and apply it to the thermodynamics of the $J_1$--$J_2$ Heisenberg model on the triangular lattice. Our continuous-METTS (C-METTS) method thus combines the entanglement efficiency of imaginary-time-evolved product states with the statistical efficiency of continuous-temperature reweighting.
\end{abstract} 

\maketitle

\begin{figure}[t]
    \centering
    \includegraphics[width=\linewidth]{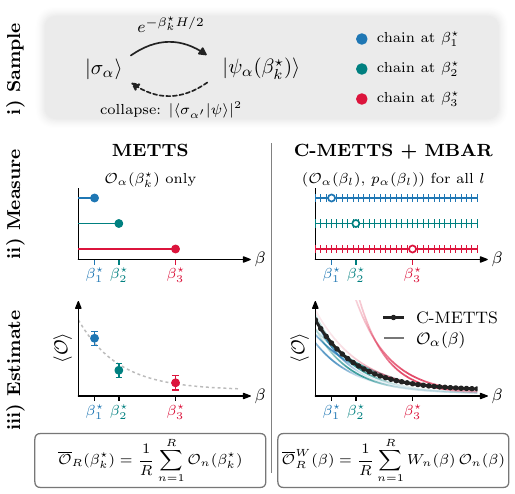}
    \caption{Schematic of conventional single-$T$ METTS vs. C-METTS. (i)~Both sample states from Markov chains at temperatures $\beta^\star_k$ via imaginary-time evolution and collapse. (ii)~METTS measures $\mathcal{O}_\alpha$ only at $\beta^\star_k$, whereas C-METTS evolves to $\beta_{\max}$, recording $\mathcal{O}_\alpha(\beta_l)$ and $p_\alpha(\beta_l)$ on a dense grid $\beta_l$. (iii)~MBAR reweights all samples from all chains with weight $W_n(\beta)$, giving $\langle\hat{\mathcal{O}}(\beta)\rangle$ over the full range $\beta_l$ rather than at the $\beta^\star_k$ only.}
    \label{fig:sketch}
\end{figure}

\emph{Introduction}---Understanding the thermodynamic behavior of strongly correlated systems remains a central challenge in contemporary physics. Basic yet fundamental thermodynamic observables, such as heat capacity, magnetic susceptibility, and thermal entropy, provide a bird's-eye view of the underlying microscopic degrees of freedom, and establish a direct link with experimental probes. However, computing these quantities from microscopic quantum many-body Hamiltonians is notoriously hard for current numerical methods. Building on the success of the density matrix renormalization group (DMRG) for ground states~\cite{White1992,White1993}, several tensor-network methods have been developed for finite temperatures: purification techniques~\cite{PhysRevLett.93.207204,PhysRevLett.93.207205,Feiguin2005,Karrasch2012,Czarnik2012,Czarnik2014,Czarnik2015,Kshetrumayum2019}, the exponential tensor renormalization group (XTRG)~\cite{PhysRevX.8.031082,Li2019,Lei2019} and its successor, the tangent-space tensor renormalization group (tanTRG)~\cite{Li2023tanRG,Lu2024,Qu2026,Li_2026}, and the minimally entangled typical thermal states (METTS) algorithm~\cite{PhysRevLett.102.190601,Stoudenmire2010,Sinha2024}. While purification, XTRG, and tanTRG represent the thermal density matrix directly as a tensor network, METTS estimates observables stochastically from an ensemble of pure states, each obtained by imaginary-time evolution of a product state. As a result, its cost per sample is comparable to that of a ground-state DMRG calculation, which has made METTS one of the methods of choice for studying the low-temperature physics of strongly correlated electrons and quantum magnets~\cite{Wietek2021,Feng2023,Sinha2025,Chalopin2026,sinha2026evolutionsuperconductivitychargeclusters,ulaga2026electronicgreensfunctionpseudogap}. However, METTS requires a separate simulation for every temperature of interest, each carrying the overhead of thermalizing a Markov chain and autocorrelation between samples. In contrast, purification, XTRG, and tanTRG provide thermal expectation values over the entire temperature range from a single simulation. Yet the METTS algorithm already generates part of this information: the imaginary-time evolution down to temperature $T$ proceeds in discrete steps, and each step produces a METTS at a higher temperature at no additional cost. As these intermediate states do not carry the correct stochastic weight, conventional implementations discard them, even though they contain enough information to reconstruct observables across the entire temperature range.

In this Letter, we remove this bottleneck by introducing the \emph{continuous} METTS (C-METTS) algorithm. As sketched in Fig.~\ref{fig:sketch}, in contrast to the conventional algorithm (which we refer to as single-$T$ METTS), C-METTS keeps track of the statistical weight of each intermediate state, so that samples collected at one temperature can be used to estimate observables at any other. The samples from all simulations are optimally combined using the so-called multistate Bennett acceptance ratio (MBAR)~\cite{Shirts2003,Tan_2004,Chodera2008}, a statistical estimator borrowed from computational biophysics, widely used to extract folding free energies and melting curves of proteins~\cite{Procacci2013,Matsunaga2022}. As a result, C-METTS yields thermal expectation values on a dense temperature grid from simulations at only a few temperatures. Beyond lowering the cost of mapping finite-temperature phase diagrams, it gives direct access to free-energy differences and to thermal derivatives, which are otherwise notoriously difficult to obtain with stochastic methods.

\emph{Reweighting in the METTS Ensemble}---In the METTS algorithm, the thermal expectation value of an observable $\hat{\mathcal{O}}$
for a Hamiltonian $\hat{\mathcal{H}}$ at inverse temperature $\beta$ is obtained from an
ensemble of pure states, generated by evolving classical product states
$|\sigma_\alpha\rangle=|\sigma^1_\alpha\rangle\cdots|\sigma^N_\alpha\rangle$ in imaginary time,
\begin{equation}
|\psi_\alpha(\beta)\rangle = \frac{e^{-\beta \hat{\mathcal{H}}/2}}{\sqrt{p_{\alpha}(\beta)}}\,|\sigma_\alpha\rangle, \quad
p_{\alpha}(\beta) = \langle\sigma_\alpha|e^{-\beta\hat{\mathcal{H}}}|\sigma_\alpha\rangle.
\label{eq:metts_state}
\end{equation}
Here, $|\sigma^j_\alpha\rangle$ is a local basis state on site $j=1\cdots N$, with $N$ the total number of sites. The factor $p_\alpha(\beta)$ is the (unnormalized) statistical weight of $|\psi_\alpha(\beta)\rangle$, and the partition function is $\mathcal{Z}(\beta)=\sum_\alpha p_\alpha(\beta)$.

The product states are sampled with the canonical probability
\begin{equation}
P_\alpha(\beta)=p_\alpha(\beta)/\mathcal{Z}(\beta),
\end{equation}
using a Markov chain that alternates between evolving the current product state to $|\psi_\alpha(\beta)\rangle$ and collapsing it onto a new product state $|\sigma_{\alpha'}\rangle$
with transition probability $T_{\alpha\rightarrow\alpha'}=|\langle\sigma_{\alpha'}|\psi_\alpha(\beta)\rangle|^2$
(see Fig.~\ref{fig:sketch}). This rule satisfies detailed balance with respect to $P_\alpha(\beta)$~\cite{PhysRevLett.102.190601,Stoudenmire2010},
so that the thermal average $\langle \hat{\mathcal{O}}\rangle_{\beta}=\sum_{\alpha} P_\alpha(\beta)\,\mathcal{O}_\alpha(\beta)$,
with $\mathcal{O}_\alpha(\beta)=\langle \psi_\alpha(\beta)|\hat{\mathcal{O}}|\psi_\alpha(\beta)\rangle$,
reduces to a sample mean over the chain,
\begin{equation}
\overline{\mathcal{O}}_R(\beta) = \frac{1}{R}\sum_{n=1}^{R} \mathcal{O}_{\alpha_n}(\beta),
\label{eq:average_estimator}
\end{equation}
where $\alpha_n$ labels the $n$-th state in the chain and $R$ is the number of samples.

Generating each METTS at the target inverse temperature $\beta^\star$ also yields the states $|\psi_\alpha(\beta)\rangle$ at all intermediate $\beta<\beta^\star$ for free. Averaging observables in them with Eq.~\eqref{eq:average_estimator}, however, gives incorrect results, since the Markov chain is
distributed according to $P_\alpha(\beta^\star)$ rather than $P_\alpha(\beta)$. Reweighting each
sample by $w_\alpha(\beta^\star,\beta) = p_\alpha(\beta)/p_\alpha(\beta^\star)$
corrects the bias, as the thermal average at $\beta$ becomes a ratio of averages at $\beta^\star$,
$\langle \hat{\mathcal{O}}\rangle_\beta = \langle w\,\mathcal{O}(\beta)\rangle_{\beta^\star}/\langle w\rangle_{\beta^\star}$,
where $\langle\cdot\rangle_{\beta^\star}$ denotes the average with respect to $P_\alpha(\beta^\star)$. Computing the weights $w_\alpha(\beta^\star,\beta)$ comes at no extra cost, since $p_\alpha(\beta)$ is the squared norm of the unnormalized METTS in Eq.~\eqref{eq:metts_state}. Replacing both averages by sample means over a chain at $\beta^\star$ yields the estimator
\begin{equation}
\overline{\mathcal{O}}^w_R(\beta)=
  \frac{\sum_{n=1}^{R} w_{\alpha_n}(\beta^\star,\beta)\, \mathcal{O}_{\alpha_n}(\beta)}
       {\sum_{n=1}^{R} w_{\alpha_n}(\beta^\star,\beta)},
\label{eq:reweighted_average}
\end{equation}
which reduces to Eq.~\eqref{eq:average_estimator} for $\beta=\beta^\star$. As originally demonstrated by Ferrenberg and Swendsen for classical Monte Carlo simulations~\cite{Ferrenberg1988}, Eq.~\eqref{eq:reweighted_average} suggests that averages at any temperature $\beta$ can be estimated from a single Markov chain sampled at $\beta^\star$.

Throughout this work, we test the C-METTS algorithm on different spin-$1/2$ antiferromagnetic (AFM) $J_1$-$J_2$ Heisenberg models,
\begin{equation}
\hat{\mathcal{H}} = J_1\sum_{\langle i,j\rangle}\hat{\boldsymbol{S}}_i\cdot\hat{\boldsymbol{S}}_j + J_2 \sum_{\langle\langle i,j\rangle\rangle}\hat{\boldsymbol{S}}_i\cdot\hat{\boldsymbol{S}}_j,
\label{eq:model}
\end{equation}
where $\hat{\boldsymbol{S}}_i=(\hat{S}^x_i,\hat{S}^y_i,\hat{S}^z_i)$ is the spin-1/2 operator on site $i$, $\langle i,j\rangle$ and $\langle\langle i,j\rangle\rangle$ denote nearest- and next-nearest-neighbor pairs, respectively.

We first apply the single-temperature reweighting to the nearest-neighbor model ($J_2=0$) on a $16\times 6$ square-lattice cylinder and benchmark the results against world-line worm-algorithm quantum Monte Carlo (QMC)~\cite{PhysRevLett.105.120603,direct_loop_qmc}. In our implementation, the imaginary-time evolution is performed on a matrix-product state (MPS) using the time-dependent variational principle (TDVP) (see SM~\cite{supplementary_mat} for details) with the time step $\tau$ (each step advances $\beta$ by $2\tau$), truncation cutoff $\varepsilon$, and maximum bond dimension $\chi_{\rm max}$ given in the figure captions. The algorithm is based on the ITensor library~\cite{itensor1,itensor2} and is publicly available~\cite{Wietek_METTS_jl_2026,D_Soares_METTSAnalysis_2026}.

To quantify the reliability of the reweighting, we use the Kish effective
sample size~\cite{Wiegand1968,Kish1995},
\begin{equation}
    R_{\rm eff}(\beta^\star,\beta)=\frac{\left[\sum_{n=1}^{R} w_{n}(\beta^\star,\beta)\right]^2}{\sum_{n=1}^{R} w_{n}^2(\beta^\star,\beta)},
    \label{eq:ess}
\end{equation}
which equals $R$ when all weights are equal and approaches $1$ when a single
sample dominates. As Eq.~\eqref{eq:reweighted_average} is a ratio of sample means, it is biased at finite $R$. To leading order in $1/R$, its variance and bias are (see SM~\cite{supplementary_mat})
\begin{equation}
    \operatorname{Var}[\overline{\mathcal{O}}^w_R] \simeq \frac{\mathbb{E}_{\varrho}\left[\tilde{\mathcal{O}}^2_\alpha (\beta) \right]}{R_{\rm eff}},
    \;\;
    \mathrm{Bias}[\overline{\mathcal{O}}^w_R] \simeq-\dfrac{\mathbb{E}_{\varrho}\left[\tilde{\mathcal{O}}_\alpha (\beta) \right]}{R_{\rm eff}},
    \label{eq:var_bias}
\end{equation}
where $\tilde{\mathcal{O}}_\alpha(\beta)=\mathcal{O}_\alpha(\beta)-\langle \hat{\mathcal{O}} \rangle_{\beta}$ and $\mathbb{E}_{\varrho}\left[f_{\alpha}\right]=\mathcal{Z}^{-1}_{\varrho}\sum_{\alpha} f_{\alpha}\; p^2_{\alpha}(\beta)/p_{\alpha}(\beta^\star)$ with $\mathcal{Z}_{\varrho}=\sum_{\alpha}p^2_{\alpha}(\beta)/p_{\alpha}(\beta^\star)$.
\begin{figure}[t]
    \centering
    \includegraphics[width=\linewidth]{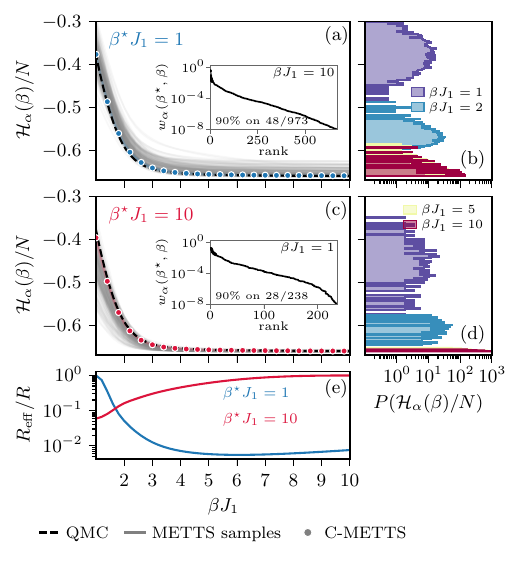}
    \caption{Single-temperature reweighting of METTS for the AFM Heisenberg model on a $16\times 6$ square-lattice cylinder with $J_2=0$. All samples are drawn at a single $\beta^\star$ ($\beta^\star J_1=1$ in (a),(b); $\beta^\star J_1=10$ in (c),(d)) and reweighted to other $\beta$. (a),(c)~Energy per site versus $\beta J_1$: energies $\mathcal{H}_\alpha(\beta)/N$ of individual samples (grey), C-METTS estimate (circles, with block-bootstrap error bands), and QMC (black line). Insets: normalized weights $w_\alpha(\beta^\star,\beta)$ sorted in descending order versus sample rank (rank~1 = largest weight). (b),(d)~Distributions of $\mathcal{H}_\alpha(\beta)/N$ at $\beta J_1=1,2,5,10$ (colors shared with the insets). (e)~Effective sample size $R_{\rm eff}$ versus $\beta J_1$ for each $\beta^\star$. $R=973$ and $R=238$ for $\beta^\star J_1=1$ and $\beta^\star J_1=10$, respectively. TDVP parameters: $\chi_{\rm max}=1024$, $\varepsilon=10^{-7}$, $\tau J_1=0.1$.}
    \label{fig:single_temperature_reweighting}
\end{figure}

Figure~\ref{fig:single_temperature_reweighting} (a),(c) compares the reweighted energies of samples from $\beta^\star J_1=1$ and $10$, respectively, with QMC. The TDVP evolution conserves $S^z_{\rm tot}$. With increasing $\beta$, each METTS approaches the lowest-energy state in the $S^z_{\rm tot}$ sector of its initial product state, with the ground state at $S^z_{\rm tot}=0$~\cite{LiebMattis1962}. At
$\beta^\star J_1=1$, many sampled product states lie outside this sector and acquire
exponentially small weights with increasing $\beta$ as indicated in the inset in (a). The distribution of $\mathcal{H}_\alpha(\beta)$ becomes skewed (Fig.~\ref{fig:single_temperature_reweighting}(b)), and
$R_{\rm eff}$ drops two orders of magnitude (Fig.~\ref{fig:single_temperature_reweighting}(e)).
The reweighted energies still agree with QMC, as the few dominant samples are $S^z_{\rm tot}=0$. However, with so few effective samples, the error cannot be reliably estimated, as it is dominated by a bias invisible to the samples themselves.

At $\beta^\star J_1=10$, nearly all samples have $S^z_{\rm tot}=0$. The METTS become nearly
indistinguishable at large $\beta$, as shown by the narrowing distribution in
Fig.~\ref{fig:single_temperature_reweighting}(d), and $R_{\rm eff}\gtrsim 0.7 R$ for
$\beta J_1\gtrsim 6$. Reweighting toward higher temperatures is less reliable, since the excited
states that dominate there are barely sampled, so the energy distribution is shifted to lower
energies, with the reweighted energy slightly underestimating the correct thermal value at small $\beta$. As shown in the inset of Fig.~\ref{fig:single_temperature_reweighting}(c), when reweighting to high temperatures, only a few samples dominate the estimator.

\textit{Error estimate for single-temperature reweighting}---The decrease of $R_{\rm eff}$ in
Fig.~\ref{fig:single_temperature_reweighting}(e) reflects the growing fluctuations of
$w_\alpha(\beta^\star,\beta)$ away from $\beta^\star$. In the SM~\cite{supplementary_mat},
we show that for large $R$,
\begin{equation}
    \frac{R_{\rm eff}(\beta^\star,\beta)}{R} \simeq
    \exp\!\Big\{-(\beta-\beta^\star)^2\,
    \operatorname{Var}_{\beta^\star}[\mathcal{H}_\alpha(\beta^\star)]\Big\},
    \label{eq:ess_gaussian}
\end{equation}
where $\operatorname{Var}_{\beta}[f_\alpha]=\mathbb{E}_\beta[f_\alpha^2]-\mathbb{E}_\beta[f_\alpha]^2$
is the variance over the METTS ensemble, with $\mathbb{E}_\beta[f_\alpha]=\sum_\alpha P_\alpha(\beta)f_\alpha$.

The variance in Eq.~\eqref{eq:ess_gaussian} is not a
thermodynamic quantity, since $\mathcal{H}_\alpha^2\neq\langle\psi_\alpha|\hat{\mathcal{H}}^2|\psi_\alpha\rangle$, so it measures the spread of energies among individual METTS and depends on the collapse basis as further discussed in SM~\cite{supplementary_mat}. It is upper bounded by the heat capacity $C$,
\begin{equation}
    0 \le \operatorname{Var}_{\beta^\star}[\mathcal{H}_\alpha(\beta^\star)] \le C(\beta^\star)/(\beta^\star)^2 .
    \label{eq:reweighting_bound}
\end{equation}
The upper bound is saturated by a classical Hamiltonian sampled in its eigenbasis, for which $\operatorname{Var}_{\beta^\star}[\mathcal{H}_\alpha]=C/(\beta^\star)^2\propto N$. $R_{\rm eff}$ then decays exponentially with $N$ and $(\beta-\beta^\star)^2$, the known result for classical Monte Carlo~\cite{Ferrenberg1995,largedeviations2014}. The lower bound is reached when all $\mathcal{H}_\alpha(\beta^\star)$ coincide. This occurs, for instance, when $|\langle m|\sigma_\alpha\rangle|^2=1/D$ for all eigenstates $|m\rangle$, with $D$ the Hilbert-space dimension. It is also approached at temperatures well below the finite-size gap $\Delta$, since then all sampled METTS approach the ground state. Remarkably, for METTS, Eq.~\eqref{eq:reweighting_bound} shows that
$\operatorname{Var}_{\beta^\star}[\mathcal{H}_\alpha]$ can
be subextensive and even independent of $N$.

\emph{Multi-temperature reweighting}---A better choice of $\beta^\star$ alone cannot remove the bias of single-temperature reweighting. Instead, we sample at several temperatures $\{\beta^\star_k\}_{k=1}^{M}$, with $R_k$ samples at $\beta^\star_k$ and $R=\sum_k R_k$, and
estimate observables at any $\beta$ from the combined samples. The simplest option is a weighted average of single-temperature estimates, $\overline{\mathcal{O}}(\beta)=\sum_k r_k\,\overline{\mathcal{O}}^w_{R_k}(\beta)$ with $\sum_k r_k=1$. However, the choice of $r_k$ is arbitrary, and each METTS is still reweighted only within its own Markov chain, even though a state that is rare at one sampling temperature may be typical at another. Importing the ideas of
MBAR~\cite{BENNETT1976,Chodera2008}, we instead reweight from the mixture distribution of all samples~\cite{shirts2017reweightingmixturedistributionbetter},
\begin{equation}
\pi_\alpha=\sum_{k=1}^{M} \frac{R_k}{R}\,\frac{p_\alpha(\beta^\star_k)}{\mathcal{Z}(\beta^\star_k)},
\label{eq:mixture}
\end{equation}
whose only unknowns are $\mathcal{Z}(\beta^\star_k)$. This keeps the weights under control for any $\beta$ whose relevant states are typical at one or more sampling temperatures. Averages at any $\beta$ are then estimated from all $R$ samples,
\begin{equation}
\begin{aligned}
\overline{\mathcal{O}}^W(\beta) &= \frac{1}{R}\sum_{n=1}^{R} W_{n}(\beta)\,\mathcal{O}_{\alpha_n}(\beta),\\
W_n(\beta) &= \frac{R\,p_{\alpha_n}(\beta)}{\sum_{k=1}^{M} R_k\, p_{\alpha_n}(\beta^\star_k)\, e^{f_k-f(\beta)}},
\end{aligned}
\label{eq:mbar_average}
\end{equation}
where $f(\beta)=-\ln\mathcal{Z}(\beta)$ and $f_k=f(\beta^\star_k)$ are reduced free energies, and $W_n(\beta)$ are the importance
weights with respect to $\pi_\alpha$. The free energies follow from requiring normalized weights,
$R^{-1}\sum_n W_n(\beta)=1$, which at the sampling temperatures gives $M$ coupled nonlinear equations,
\begin{equation}
e^{-f_j} = \sum_{n=1}^{R} \frac{p_{\alpha_n}(\beta_{j}^{\star})}{\sum_{k=1}^{M} R_{k}\, p_{\alpha_n}(\beta_{k}^{\star})\,e^{f_{k}}}, \quad j=1,\dots,M.
\label{eq:mbar_sce}
\end{equation}
We solve them by fixed-point iteration~\cite{Chodera2008}. They fix $f_k$ up to a common constant, which cancels in $W_n(\beta)$, and the same normalization then gives $f(\beta)$ at any value of $\beta$. As we show in the SM~\cite{supplementary_mat}, the solution of Eq.~\eqref{eq:mbar_sce} is the
maximum-likelihood estimate of the partition functions~\cite{Kong2003,Tan_2004}. MBAR is
therefore consistent and asymptotically of minimum variance for uncorrelated samples.

\begin{figure}
    \centering
    \includegraphics[width=\linewidth]{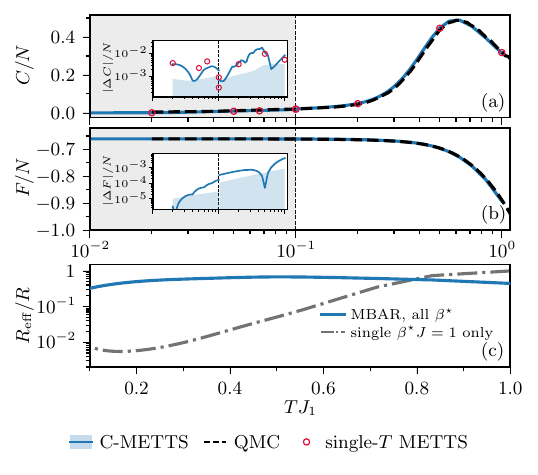}
    \caption{Temperature dependence of the specific heat (a) and free energy (b) of the AFM Heisenberg model on a $16\times 6$ square-lattice cylinder, obtained with C-METTS (solid blue line), single-$T$ METTS at the sampling temperatures (red circles), and QMC (black dashed line). The C-METTS results were obtained from two temperature bins, $\beta^\star J_1 = \{1,2,5,10\}$ (white background) and $\beta^\star J_1 = \{10,15,20,50\}$ (grey background). Each sampling temperature used $50$--$200$ and $200$--$1000$ states in the low- and high-temperature bins, respectively. The insets show the absolute difference between the C-METTS and QMC results. The QMC specific heat is obtained by finite differences of the energy. The free energy is defined up to an additive constant, which we fix by setting the C-METTS free energy equal to the C-METTS energy (i.e., the ground-state energy) at the lowest temperature, and we align the QMC curve with C-METTS at the lowest QMC temperature. (c) $R_{\rm eff}$ of MBAR and of single-temperature reweighting at $\beta^\star J_1=1$. TDVP parameters: $\chi_{\rm max}=1024$, $\varepsilon=10^{-7}$, $\tau J_1=0.1$ (first bin) and $0.5$ (second bin).}
    \label{fig:thermodynamics_MBAR_square_lattice}
\end{figure}

Notably, $f(\beta)$ gives direct access to the free energy $F(\beta)=f(\beta)/\beta$ and the thermal entropy $S(\beta)=\beta\langle\hat{\mathcal{H}}\rangle_\beta-f(\beta)$. The common constant left undetermined in $f$ shifts $S$ by a constant and $F$ by a term linear in $T$. In single-$T$ METTS, both require thermodynamic integration of the energy over a dense temperature grid of independent simulations, precisely the cost MBAR avoids. MBAR also yields the specific heat without doing finite differences between independent simulations (see SM~\cite{supplementary_mat}).

We check the choice of sampling temperatures by monitoring $R_{\rm eff}$ and the MBAR overlap matrix~\cite{Klimovich2015}, whose off-diagonal elements quantify how much samples from $\beta^\star_l$ contribute at $\beta^\star_k$ (see SM~\cite{supplementary_mat}). Here, $R_{\rm eff}$ is computed from Eq.~\eqref{eq:ess} with the MBAR weights $W_n(\beta)$ in place of $w_n(\beta^\star,\beta)$.

In classical Monte Carlo, the energy of a configuration fixes its weight at every temperature~\cite{supplementary_mat}, so the target temperatures can be chosen after the simulation. In C-METTS, by contrast, $p_\alpha(\beta)$ and $\mathcal{O}_\alpha(\beta)$ must be computed by imaginary-time evolution on a temperature grid fixed \emph{a priori}. Moreover, MBAR requires the weight of every sample at every $\beta^\star_k$, so each METTS would have to be evolved to $\beta_{\max}=\max_k\beta^\star_k$. This is wasteful, high temperatures need many samples, but evolving all of them to low temperatures is costly, and few suffice there. We therefore group the sampling temperatures into bins, let adjacent bins share one temperature, and perform MBAR independently in each bin. Samples then evolve only to the largest $\beta$ in their bin, and the shared temperatures allow neighboring bins to be cross-checked. In practice, we generate the Markov chains with a coarse time step and re-evolve a subset of thermalized, decorrelated samples with a finer step, chosen to be the finest in the high-temperature bin, since $\delta T\simeq 2\tau/\beta^2$.
\begin{figure}
    \centering
    \includegraphics[width=\linewidth]{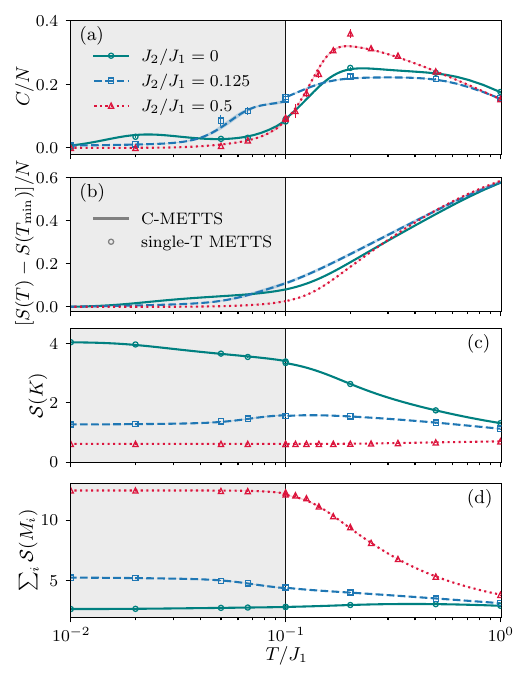}
    \caption{Thermodynamics of the triangular-lattice $J_1$--$J_2$ Heisenberg model on a YC6 cylinder
($12\times6$) for $J_2/J_1=0$, $0.125$, $0.5$: (a) specific heat, (b) thermal entropy measured from its value at $T_{\min}=0.01J_1$, and static
spin structure factor at (c) $K$ and (d) $M$. The temperature bins are $\beta^\star J_1=\{1,2,5,10\}$ (white background) and $\{10,15,20,50\}$
(grey), with $\beta^\star J_1=3,4,6,7,8,9$ added to the first bin for $J_2/J_1=0.5$. Lines are C-METTS and symbols single-$T$ METTS at the sampling temperatures. Each sampling temperature used $50$--$200$ and $200$--$500$ states in the low- and high-temperature bins, respectively. TDVP parameters: $\chi_{\max}=2048$, $\varepsilon=10^{-6}$, $\tau J_1=0.1$ (first bin) and
$0.5$ (second bin).}
\label{fig:thermodynamics_MBAR_triangular_lattice}
\end{figure}

\emph{Square- and triangular-lattice AFM}---We test C-METTS with MBAR on the square- and triangular-lattice Heisenberg AFM (benchmarks against free fermions and the finite-temperature Lanczos method are given in the SM~\cite{supplementary_mat}). For the square lattice, Fig.~\ref{fig:thermodynamics_MBAR_square_lattice} compares the specific heat (a) and free energy (b) with QMC. We use two bins, $\{\beta^\star J_1\}=\{1,2,5,10\}$ and $\{10,15,20,50\}$, evaluated with spacings $\tau J_1=0.1$ and $0.5$, respectively. As $\beta^\star\Delta\gg1$, the low-temperature bin extends to $T/J_1=0.01$. Unlike single-temperature reweighting, $R_{\rm eff}/R$ never drops by orders of magnitude (Fig.~\ref{fig:thermodynamics_MBAR_square_lattice}(c)). The remaining deviations from QMC exceed statistical errors but are already present at the sampling temperatures and therefore stem from MPS compression rather than MBAR~\cite{supplementary_mat}. Seven sampling temperatures therefore yield the thermodynamics at 136 temperatures.

We next turn to the frustrated $J_1$--$J_2$ model on the triangular lattice (Eq.~\eqref{eq:model}) on a $12\times6$ YC6 cylinder at $J_2/J_1=0$, $0.125$, and $0.5$. Figure~\ref{fig:thermodynamics_MBAR_triangular_lattice} shows the specific heat (a), entropy (b), and static structure factor $\mathcal{S}(\boldsymbol{q})$ at the $K$ (c) and $M$ (d) points.  At $J_2=0$, the ground state is $120^\circ$ N\'eel ordered~\cite{Huse1988,Bernu1992,Capriotti1999,White2007}. The specific heat drops around $T\approx0.22J_1$, a scale attributed to roton-like excitations~\cite{Lei2019}, below which $\mathcal{S}(K)$ grows rapidly. At $J_2/J_1=0.5$, the stripy ground state shows up as growth of $\mathcal{S}(M)$, summed over the $M$ points. A specific-heat peak at $T\approx0.2J_1$, together with a sharp drop in entropy, signals the onset of stripy order breaking the mirror symmetry between the two equivalent $M$ points, a cylinder precursor of the $C_3$-breaking transition in 2D. (The direct estimate at $\beta^\star J_1=5$ lies $3\sigma$ above MBAR, owing to limited sampling at the peak~\cite{supplementary_mat}.) At $J_2/J_1=0.125$, the classical transition point, where a gapless $U(1)$ Dirac spin liquid has been proposed~\cite{Iqbal2016,Hu2019,Wietek2024}, the behavior is intermediate between the two cases.

\emph{Conclusions}---We have introduced continuous METTS (C-METTS), which eliminates the need to run an independent Markov chain at every temperature of interest. We showed that reweighting can be more favorable for METTS compared to classical Monte Carlo, as the variance of the estimator is reduced by trading the sample-to-sample fluctuations across the ensemble for quantum fluctuations within each METTS. Therefore, single-temperature reweighting is already accurate at low temperatures, but the spread of the reweighting factors can leave its errors uncontrolled. Embedding it in MBAR restores control over these errors and gives the free energies as a by-product. In practice, a few simulated temperatures sufficed to reconstruct thermal expectation values on a dense grid for both the square-lattice and the triangular-lattice $J_1$--$J_2$ Heisenberg model.

Together with its modest bond-dimension requirements, this makes C-METTS a prime tool for the thermodynamics of quantum many-body systems. Direct access to free energies and entropies makes it possible to identify signatures of fractionalization, such as entropy plateaus and the stepwise release of entropy reflected in multiple peaks of the specific heat.

\emph{Acknowledgments}---We thank Martin Ulaga for enlightening discussions and comments on the early versions of the draft. A.W. acknowledges support by the German Research Foundation (DFG) through the Emmy Noether program (Grant No. 509755282). Funded by the European Union (ERC, MoNiKa, 101220368). Views and opinions expressed are however those of the author(s) only and do not necessarily reflect those of the European Union or the European Research Council. The numerical calculations presented in this work were performed in the Max Planck Institute for the Physics of Complex Systems computing infrastructure.

\nocite{Ferrenberg1988,Stoudenmire2010,Rokhsar1988,Chodera2008,shirts2017reweightingmixturedistributionbetter,Kong2003,Klimovich2015,Mey2020,Jordan1928,Fradkin_2013,Fradkin2021,DiFrancesco1997,Sugiura2012,Sugiura2013,Jakli1994,PhysRevResearch.2.013205,xdiag1,xdiag2,PhysRevLett.107.070601,PhysRevLett.91.147902,PhysRevLett.93.040502,PhysRevLett.98.070201,Wietek2021,PhysRevB.102.094315}
\bibliography{bib}

@Article{White1993,
  author    = {White, Steven R.},
  journal   = {Phys. Rev. B},
  title     = {Density-matrix algorithms for quantum renormalization groups},
  year      = {1993},
  month     = oct,
  pages     = {10345--10356},
  volume    = {48},
  doi       = {10.1103/PhysRevB.48.10345},
  issue     = {14},
  numpages  = {0},
  publisher = {American Physical Society},
}

@Article{White1992,
  author    = {White, Steven R.},
  journal   = {Phys. Rev. Lett.},
  title     = {Density matrix formulation for quantum renormalization groups},
  year      = {1992},
  issn      = {0031-9007},
  month     = nov,
  number    = {19},
  pages     = {2863--2866},
  volume    = {69},
  doi       = {10.1103/physrevlett.69.2863},
  fjournal  = {Physical Review Letters},
  publisher = {American Physical Society (APS)},
}

@Article{PhysRevX.8.031082,
  author    = {Chen, Bin-Bin and Chen, Lei and Chen, Ziyu and Li, Wei and Weichselbaum, Andreas},
  journal   = {Phys. Rev. X},
  title     = {Exponential Thermal Tensor Network Approach for Quantum Lattice Models},
  year      = {2018},
  month     = sep,
  pages     = {031082},
  volume    = {8},
  doi       = {10.1103/PhysRevX.8.031082},
  issue     = {3},
  numpages  = {29},
  publisher = {American Physical Society},
}

@Article{Li2019,
  author    = {Li, Han and Chen, Bin-Bin and Chen, Ziyu and von Delft, Jan and Weichselbaum, Andreas and Li, Wei},
  journal   = {Phys. Rev. B},
  title     = {Thermal tensor renormalization group simulations of square-lattice quantum spin models},
  year      = {2019},
  month     = jul,
  pages     = {045110},
  volume    = {100},
  doi       = {10.1103/PhysRevB.100.045110},
  issue     = {4},
  numpages  = {17},
  publisher = {American Physical Society},
}

@Article{Feiguin2005,
  author    = {Feiguin, Adrian E. and White, Steven R.},
  journal   = {Phys. Rev. B},
  title     = {Finite-temperature density matrix renormalization using an enlarged Hilbert space},
  year      = {2005},
  month     = dec,
  pages     = {220401(R)},
  volume    = {72},
  doi       = {10.1103/PhysRevB.72.220401},
  issue     = {22},
  numpages  = {4},
  publisher = {American Physical Society},
}

@Article{PhysRevLett.102.190601,
  author    = {White, Steven R.},
  journal   = {Phys. Rev. Lett.},
  title     = {Minimally Entangled Typical Quantum States at Finite Temperature},
  year      = {2009},
  month     = may,
  pages     = {190601},
  volume    = {102},
  doi       = {10.1103/PhysRevLett.102.190601},
  issue     = {19},
  numpages  = {4},
  publisher = {American Physical Society},
}

@Article{Stoudenmire2010,
  author    = {Stoudenmire, E M and White, Steven R},
  journal   = {New J. Phys.},
  title     = {Minimally entangled typical thermal state algorithms},
  year      = {2010},
  issn      = {1367-2630},
  month     = may,
  number    = {5},
  pages     = {055026},
  volume    = {12},
  doi       = {10.1088/1367-2630/12/5/055026},
  fjournal  = {New Journal of Physics},
  publisher = {IOP Publishing},
}

@Article{Wietek2021,
  author    = {Wietek, Alexander and He, Yuan-Yao and White, Steven R. and Georges, Antoine and Stoudenmire, E. Miles},
  journal   = {Phys. Rev. X},
  title     = {Stripes, Antiferromagnetism, and the Pseudogap in the Doped Hubbard Model at Finite Temperature},
  year      = {2021},
  month     = jul,
  pages     = {031007},
  volume    = {11},
  doi       = {10.1103/PhysRevX.11.031007},
  issue     = {3},
  numpages  = {24},
  publisher = {American Physical Society},
}

@Article{Feng2023,
  author    = {Feng, Chunhan and Stoudenmire, E. Miles and Wietek, Alexander},
  journal   = {Phys. Rev. B},
  title     = {Bose-Einstein condensation in honeycomb dimer magnets and ${\mathrm{Yb}}_{2}{\mathrm{Si}}_{2}{\mathrm{O}}_{7}$},
  year      = {2023},
  month     = may,
  pages     = {205150},
  volume    = {107},
  doi       = {10.1103/PhysRevB.107.205150},
  issue     = {20},
  numpages  = {7},
  publisher = {American Physical Society},
}

@Article{Sinha2025,
  author    = {Sinha, Aritra and Wietek, Alexander},
  journal   = {Nat. Commun.},
  title     = {Forestalled phase separation as the precursor to stripe order},
  year      = {2025},
  issn      = {2041-1723},
  month     = nov,
  number    = {1},
  volume    = {16},
  doi       = {10.1038/s41467-025-66563-5},
  fjournal  = {Nature Communications},
  publisher = {Springer Science and Business Media LLC},
}

@Misc{sinha2026evolutionsuperconductivitychargeclusters,
  author        = {Aritra Sinha and Hannes Karlsson and Martin Ulaga and Alexander Wietek},
  title         = {Evolution of superconductivity from charge clusters to stripes in the $t$-$t'$-$J$ model},
  year          = {2026},
  archiveprefix = {arXiv},
  doi           = {10.48550/arxiv.2603.20368},
  eprint        = {2603.20368},
  eprinttype    = {arxiv},
  primaryclass  = {cond-mat.str-el},
}

@Article{Sinha2024,
  author    = {Sinha, Aritra and Rams, Marek M. and Dziarmaga, Jacek},
  journal   = {Phys. Rev. B},
  title     = {Efficient representation of minimally entangled typical thermal states in two dimensions via projected entangled pair states},
  year      = {2024},
  month     = jan,
  pages     = {045136},
  volume    = {109},
  doi       = {10.1103/PhysRevB.109.045136},
  issue     = {4},
  numpages  = {13},
  publisher = {American Physical Society},
}

@Article{Chalopin2026,
  author    = {Chalopin, Thomas and Bojovi{\'{c}}, Petar and Wang, Si and Franz, Titus and Sinha, Aritra and Wang, Zhenjiu and Bourgund, Dominik and Obermeyer, Johannes and Grusdt, Fabian and Bohrdt, Annabelle and Pollet, Lode and Wietek, Alexander and Georges, Antoine and Hilker, Timon and Bloch, Immanuel},
  journal   = {Proc. Natl. Acad. Sci.},
  title     = {Observation of emergent scaling of spin--charge correlations at the onset of the pseudogap},
  year      = {2026},
  issn      = {1091-6490},
  month     = jan,
  number    = {4},
  volume    = {123},
  doi       = {10.1073/pnas.2525539123},
  fjournal  = {Proceedings of the National Academy of Sciences},
  publisher = {National Academy of Sciences},
}

@Article{PhysRevLett.105.120603,
  author    = {Suwa, Hidemaro and Todo, Synge},
  journal   = {Phys. Rev. Lett.},
  title     = {Markov Chain Monte Carlo Method without Detailed Balance},
  year      = {2010},
  month     = sep,
  pages     = {120603},
  volume    = {105},
  doi       = {10.1103/PhysRevLett.105.120603},
  issue     = {12},
  numpages  = {4},
  publisher = {American Physical Society},
}

@Article{Ferrenberg1988,
  author    = {Ferrenberg, Alan M. and Swendsen, Robert H.},
  journal   = {Phys. Rev. Lett.},
  title     = {New Monte Carlo technique for studying phase transitions},
  year      = {1988},
  month     = dec,
  pages     = {2635--2638},
  volume    = {61},
  doi       = {10.1103/PhysRevLett.61.2635},
  issue     = {23},
  numpages  = {0},
  publisher = {American Physical Society},
}

@Article{Ferrenberg1995,
  author    = {Ferrenberg, Alan M. and Landau, D. P. and Swendsen, Robert H.},
  journal   = {Phys. Rev. E},
  title     = {Statistical errors in histogram reweighting},
  year      = {1995},
  month     = may,
  pages     = {5092--5100},
  volume    = {51},
  doi       = {10.1103/PhysRevE.51.5092},
  issue     = {5},
  numpages  = {0},
  publisher = {American Physical Society},
}

@Article{Kong2003,
  author   = {Kong, A. and McCullagh, P. and Meng, X.-L. and Nicolae, D. and Tan, Z.},
  journal  = {J. R. Stat. Soc. B},
  title    = {A theory of statistical models for Monte Carlo integration},
  year     = {2003},
  number   = {3},
  pages    = {585--604},
  volume   = {65},
  doi      = {10.1111/1467-9868.00404},
  fjournal = {Journal of the Royal Statistical Society: Series B (Statistical Methodology)},
}

@Article{PhysRevResearch.2.013205,
  author    = {Morita, Katsuhiro and Tohyama, Takami},
  journal   = {Phys. Rev. Res.},
  title     = {Finite-temperature properties of the Kitaev-Heisenberg models on kagome and triangular lattices studied by improved finite-temperature Lanczos methods},
  year      = {2020},
  month     = feb,
  pages     = {013205},
  volume    = {2},
  doi       = {10.1103/PhysRevResearch.2.013205},
  issue     = {1},
  numpages  = {11},
  publisher = {American Physical Society},
}

@Article{LiebMattis1962,
  author   = {Lieb, Elliott and Mattis, Daniel},
  journal  = {J. Math. Phys.},
  title    = {Ordering Energy Levels of Interacting Spin Systems},
  year     = {1962},
  issn     = {0022-2488},
  month    = jul,
  number   = {4},
  pages    = {749--751},
  volume   = {3},
  doi      = {10.1063/1.1724276},
  fjournal = {Journal of Mathematical Physics},
}

@Article{PhysRevLett.91.147902,
  author    = {Vidal, Guifr\'e},
  journal   = {Phys. Rev. Lett.},
  title     = {Efficient Classical Simulation of Slightly Entangled Quantum Computations},
  year      = {2003},
  month     = oct,
  pages     = {147902},
  volume    = {91},
  doi       = {10.1103/PhysRevLett.91.147902},
  issue     = {14},
  numpages  = {4},
  publisher = {American Physical Society},
}

@Article{PhysRevLett.93.040502,
  author    = {Vidal, Guifr\'e},
  journal   = {Phys. Rev. Lett.},
  title     = {Efficient Simulation of One-Dimensional Quantum Many-Body Systems},
  year      = {2004},
  month     = jul,
  pages     = {040502},
  volume    = {93},
  doi       = {10.1103/PhysRevLett.93.040502},
  issue     = {4},
  numpages  = {4},
  publisher = {American Physical Society},
}

@Article{PhysRevLett.98.070201,
  author    = {Vidal, G.},
  journal   = {Phys. Rev. Lett.},
  title     = {Classical Simulation of Infinite-Size Quantum Lattice Systems in One Spatial Dimension},
  year      = {2007},
  month     = feb,
  pages     = {070201},
  volume    = {98},
  doi       = {10.1103/PhysRevLett.98.070201},
  issue     = {7},
  numpages  = {4},
  publisher = {American Physical Society},
}

@Article{PhysRevLett.107.070601,
  author    = {Haegeman, Jutho and Cirac, J. Ignacio and Osborne, Tobias J. and Pi\ifmmode \check{z}\else \v{z}\fi{}orn, Iztok and Verschelde, Henri and Verstraete, Frank},
  journal   = {Phys. Rev. Lett.},
  title     = {Time-Dependent Variational Principle for Quantum Lattices},
  year      = {2011},
  month     = aug,
  pages     = {070601},
  volume    = {107},
  doi       = {10.1103/PhysRevLett.107.070601},
  issue     = {7},
  numpages  = {5},
  publisher = {American Physical Society},
}

@Article{PhysRevB.102.094315,
  author    = {Yang, Mingru and White, Steven R.},
  journal   = {Phys. Rev. B},
  title     = {Time-dependent variational principle with ancillary Krylov subspace},
  year      = {2020},
  month     = sep,
  pages     = {094315},
  volume    = {102},
  doi       = {10.1103/PhysRevB.102.094315},
  issue     = {9},
  numpages  = {6},
  publisher = {American Physical Society},
}

@Article{Jordan1928,
  author    = {P. Jordan and E. Wigner},
  journal   = {Z. f{\"{u}}r Phys.},
  title     = {{{\"{U}}}ber das Paulische {{\"{A}}}quivalenzverbot},
  year      = {1928},
  month     = sep,
  number    = {9-10},
  pages     = {631--651},
  volume    = {47},
  doi       = {10.1007/bf01331938},
  fjournal  = {Zeitschrift f{\"{u}}r Physik},
  publisher = {Springer Science and Business Media {LLC}},
}

@Article{Chodera2008,
  author   = {Shirts, Michael R. and Chodera, John D.},
  journal  = {J. Chem. Phys.},
  title    = {Statistically optimal analysis of samples from multiple equilibrium states},
  year     = {2008},
  issn     = {0021-9606},
  month    = sep,
  number   = {12},
  pages    = {124105},
  volume   = {129},
  doi      = {10.1063/1.2978177},
  fjournal = {The Journal of Chemical Physics},
}

@Article{Tan_2004,
  author    = {Zhiqiang Tan},
  journal   = {J. Amer. Statistical Assoc.},
  title     = {On a Likelihood Approach for Monte Carlo Integration},
  year      = {2004},
  issn      = {0162-1459},
  number    = {468},
  pages     = {1027--1036},
  volume    = {99},
  fjournal  = {Journal of the American Statistical Association},
  publisher = {[American Statistical Association, Taylor & Francis, Ltd.]},
  url       = {http://www.jstor.org/stable/27590482},
  urldate   = {2026-05-19},
}

@Misc{shirts2017reweightingmixturedistributionbetter,
  author        = {Michael R. Shirts},
  title         = {Reweighting from the mixture distribution as a better way to describe the Multistate Bennett Acceptance Ratio},
  year          = {2017},
  archiveprefix = {arXiv},
  doi           = {10.48550/arxiv.1704.00891},
  eprint        = {1704.00891},
  eprinttype    = {arxiv},
  primaryclass  = {cond-mat.stat-mech},
}

@Article{Klimovich2015,
  author    = {Klimovich, Pavel V. and Shirts, Michael R. and Mobley, David L.},
  journal   = {J. Comput.-Aided Mol. Des.},
  title     = {Guidelines for the analysis of free energy calculations},
  year      = {2015},
  issn      = {1573-4951},
  month     = mar,
  number    = {5},
  pages     = {397--411},
  volume    = {29},
  doi       = {10.1007/s10822-015-9840-9},
  fjournal  = {Journal of Computer-Aided Molecular Design},
  publisher = {Springer Science and Business Media LLC},
}

@Article{PhysRevLett.93.207204,
  author    = {Verstraete, F. and Garc\'{\i}a-Ripoll, J. J. and Cirac, J. I.},
  journal   = {Phys. Rev. Lett.},
  title     = {Matrix Product Density Operators: Simulation of Finite-Temperature and Dissipative Systems},
  year      = {2004},
  month     = nov,
  pages     = {207204},
  volume    = {93},
  doi       = {10.1103/PhysRevLett.93.207204},
  issue     = {20},
  numpages  = {4},
  publisher = {American Physical Society},
}

@Article{PhysRevLett.93.207205,
  author    = {Zwolak, Michael and Vidal, Guifr\'e},
  journal   = {Phys. Rev. Lett.},
  title     = {Mixed-State Dynamics in One-Dimensional Quantum Lattice Systems: A Time-Dependent Superoperator Renormalization Algorithm},
  year      = {2004},
  month     = nov,
  pages     = {207205},
  volume    = {93},
  doi       = {10.1103/PhysRevLett.93.207205},
  issue     = {20},
  numpages  = {4},
  publisher = {American Physical Society},
}

@Article{Czarnik2012,
  author    = {Czarnik, Piotr and Cincio, Lukasz and Dziarmaga, Jacek},
  journal   = {Phys. Rev. B},
  title     = {Projected entangled pair states at finite temperature: Imaginary time evolution with ancillas},
  year      = {2012},
  month     = dec,
  pages     = {245101},
  volume    = {86},
  doi       = {10.1103/PhysRevB.86.245101},
  issue     = {24},
  numpages  = {6},
  publisher = {American Physical Society},
}

@Article{Czarnik2014,
  author    = {Czarnik, Piotr and Dziarmaga, Jacek},
  journal   = {Phys. Rev. B},
  title     = {Fermionic projected entangled pair states at finite temperature},
  year      = {2014},
  month     = jul,
  pages     = {035144},
  volume    = {90},
  doi       = {10.1103/PhysRevB.90.035144},
  issue     = {3},
  numpages  = {7},
  publisher = {American Physical Society},
}

@Article{Czarnik2015,
  author    = {Czarnik, Piotr and Dziarmaga, Jacek},
  journal   = {Phys. Rev. B},
  title     = {Projected entangled pair states at finite temperature: Iterative self-consistent bond renormalization for exact imaginary time evolution},
  year      = {2015},
  month     = jul,
  pages     = {035120},
  volume    = {92},
  doi       = {10.1103/PhysRevB.92.035120},
  issue     = {3},
  numpages  = {8},
  publisher = {American Physical Society},
}

@Article{Karrasch2012,
  author    = {Karrasch, C. and Bardarson, J. H. and Moore, J. E.},
  journal   = {Phys. Rev. Lett.},
  title     = {Finite-Temperature Dynamical Density Matrix Renormalization Group and the Drude Weight of Spin-$1/2$ Chains},
  year      = {2012},
  month     = may,
  pages     = {227206},
  volume    = {108},
  doi       = {10.1103/PhysRevLett.108.227206},
  issue     = {22},
  numpages  = {5},
  publisher = {American Physical Society},
}

@Article{Kshetrumayum2019,
  author    = {Kshetrimayum, A. and Rizzi, M. and Eisert, J. and Or{\'u}s, R.},
  journal   = {Phys. Rev. Lett.},
  title     = {Tensor Network Annealing Algorithm for Two-Dimensional Thermal States},
  year      = {2019},
  month     = feb,
  pages     = {070502},
  volume    = {122},
  doi       = {10.1103/PhysRevLett.122.070502},
  issue     = {7},
  numpages  = {6},
  publisher = {American Physical Society},
}

@Article{Li2023tanRG,
  author    = {Li, Qiaoyi and Gao, Yuan and He, Yuan-Yao and Qi, Yang and Chen, Bin-Bin and Li, Wei},
  journal   = {Phys. Rev. Lett.},
  title     = {Tangent Space Approach for Thermal Tensor Network Simulations of the 2D Hubbard Model},
  year      = {2023},
  month     = jun,
  pages     = {226502},
  volume    = {130},
  doi       = {10.1103/PhysRevLett.130.226502},
  issue     = {22},
  numpages  = {8},
  publisher = {American Physical Society},
}

@Article{Qu2026,
  author    = {Qu, Xing-Zhou and Qu, Dai-Wei and Li, Qiaoyi and Li, Wei and Su, Gang},
  journal   = {Phys. Rev. B},
  title     = {$d$-wave FFLO state and charge-$2e$ supersolidity in the $t\text{\ensuremath{-}}{t}^{\ensuremath{'}}\text{\ensuremath{-}}J$ model under Zeeman fields},
  year      = {2026},
  month     = aug,
  pages     = {094518},
  volume    = {114},
  doi       = {10.1103/9twy-nw3v},
  issue     = {9},
  numpages  = {7},
  publisher = {American Physical Society},
}

@Article{Lu2024,
  author    = {Lu, Hongyu and Sun, Kai and Meng, Zi Yang and Chen, Bin-Bin},
  journal   = {Phys. Rev. B},
  title     = {Ubiquitous nematic Dirac semimetal emerging from interacting quadratic band touching systems},
  year      = {2024},
  month     = feb,
  pages     = {L081106},
  volume    = {109},
  doi       = {10.1103/PhysRevB.109.L081106},
  issue     = {8},
  numpages  = {6},
  publisher = {American Physical Society},
}

@Article{Li_2026,
  author    = {Li, Qiaoyi and Qu, Dai-Wei and Chen, Bin-Bin and Shi, Tao and Li, Wei},
  journal   = {Phys. Rev. B},
  title     = {Thermal tensor network simulations of lattice fermions with fixed filling},
  year      = {2026},
  issn      = {2469-9969},
  month     = feb,
  number    = {8},
  volume    = {113},
  doi       = {10.1103/xl6n-9tbh},
  fjournal  = {Physical Review B},
  publisher = {American Physical Society (APS)},
}

@Misc{ulaga2026electronicgreensfunctionpseudogap,
  author        = {Martin Ulaga and Aritra Sinha and Alexander Wietek},
  title         = {Electronic Green's function across the pseudogap to stripe transition in the $t$-$t'$-$J$ model},
  year          = {2026},
  archiveprefix = {arXiv},
  doi           = {10.48550/arxiv.2606.16968},
  eprint        = {2606.16968},
  eprinttype    = {arxiv},
  primaryclass  = {cond-mat.str-el},
}

@Article{Lei2019,
  author    = {Chen, Lei and Qu, Dai-Wei and Li, Han and Chen, Bin-Bin and Gong, Shou-Shu and von Delft, Jan and Weichselbaum, Andreas and Li, Wei},
  journal   = {Phys. Rev. B},
  title     = {Two-temperature scales in the triangular-lattice Heisenberg antiferromagnet},
  year      = {2019},
  month     = apr,
  pages     = {140404(R)},
  volume    = {99},
  doi       = {10.1103/PhysRevB.99.140404},
  issue     = {14},
  numpages  = {6},
  publisher = {American Physical Society},
}

@Article{Mey2020,
  author    = {Mey, Antonia S.J.S. and Allen, Bryce K. and Bruce Macdonald, Hannah E. and Chodera, John D. and Hahn, David F. and Kuhn, Maximilian and Michel, Julien and Mobley, David L. and Naden, Levi N. and Prasad, Samarjeet and Rizzi, Andrea and Scheen, Jenke and Shirts, Michael R. and Tresadern, Gary and Xu, Haufeng},
  journal   = {Living Journal of Computational Molecular Science},
  title     = {Best Practices for Alchemical Free Energy Calculations [Article v1.0]},
  year      = {2020},
  issn      = {2575-6524},
  number    = {1},
  volume    = {2},
  doi       = {10.33011/livecoms.2.1.18378},
  publisher = {University of Colorado at Boulder},
}

@misc{supplementary_mat,
      title={See Supplemental Material, where we provide additional results and detail the numerical and analytical methods used in this Letter. It includes Refs.~\cite{Ferrenberg1988,Stoudenmire2010,Rokhsar1988,Chodera2008,shirts2017reweightingmixturedistributionbetter,Kong2003,Klimovich2015,Mey2020,Jordan1928,Fradkin_2013,Fradkin2021,DiFrancesco1997,Sugiura2012,Sugiura2013,Jakli1994,PhysRevResearch.2.013205,xdiag1,xdiag2,PhysRevLett.107.070601,PhysRevLett.91.147902,PhysRevLett.93.040502,PhysRevLett.98.070201,Wietek2021,PhysRevB.102.094315}}, 
      author={},
      eprint={},
      archivePrefix={},
      primaryClass={}
}

@Article{Matsunaga2022,
  author    = {Matsunaga, Yasuhiro and Kamiya, Motoshi and Oshima, Hiraku and Jung, Jaewoon and Ito, Shingo and Sugita, Yuji},
  journal   = {Biophys. Rev.},
  title     = {Use of multistate Bennett acceptance ratio method for free-energy calculations from enhanced sampling and free-energy perturbation},
  year      = {2022},
  issn      = {1867-2469},
  month     = dec,
  number    = {6},
  pages     = {1503--1512},
  volume    = {14},
  doi       = {10.1007/s12551-022-01030-9},
  fjournal  = {Biophysical Reviews},
  publisher = {Springer Science and Business Media LLC},
}

@Article{Bennett1976,
  author    = {Bennett, Charles H},
  journal   = {J. Comput. Phys.},
  title     = {Efficient estimation of free energy differences from Monte Carlo data},
  year      = {1976},
  issn      = {0021-9991},
  month     = oct,
  number    = {2},
  pages     = {245--268},
  volume    = {22},
  doi       = {10.1016/0021-9991(76)90078-4},
  fjournal  = {Journal of Computational Physics},
  publisher = {Elsevier BV},
}

@Article{Procacci2013,
  author    = {Procacci, Piero},
  journal   = {J. Chem. Phys.},
  title     = {Multiple Bennett acceptance ratio made easy for replica exchange simulations},
  year      = {2013},
  issn      = {1089-7690},
  month     = sep,
  number    = {12},
  volume    = {139},
  doi       = {10.1063/1.4821814},
  fjournal  = {The Journal of Chemical Physics},
  publisher = {AIP Publishing},
}

@Article{Shirts2003,
  author    = {Shirts, Michael R. and Bair, Eric and Hooker, Giles and Pande, Vijay S.},
  journal   = {Phys. Rev. Lett.},
  title     = {Equilibrium Free Energies from Nonequilibrium Measurements Using Maximum-Likelihood Methods},
  year      = {2003},
  month     = oct,
  pages     = {140601},
  volume    = {91},
  doi       = {10.1103/PhysRevLett.91.140601},
  issue     = {14},
  numpages  = {4},
  publisher = {American Physical Society},
}

@Article{Wiegand1968,
  author    = {Wiegand, H.},
  journal   = {Biometr. Z.},
  title     = {Kish, L.: Survey Sampling. John Wiley \& Sons, Inc., New York, London 1965, IX + 643 S., 31 Abb., 56 Tab., Preis 83 s.},
  year      = {1968},
  issn      = {0006-3452},
  month     = jan,
  number    = {1},
  pages     = {88--89},
  volume    = {10},
  doi       = {10.1002/bimj.19680100122},
  fjournal  = {Biometrische Zeitschrift},
  publisher = {Wiley},
}

@Book{largedeviations2014,
  publisher = {Springer Berlin Heidelberg},
  title     = {Large Deviations in Physics: The Legacy of the Law of Large Numbers},
  year      = {2014},
  isbn      = {9783642542510},
  doi       = {10.1007/978-3-642-54251-0},
  fjournal  = {Lecture Notes in Physics},
  issn      = {1616-6361},
  journal   = {Lect. Notes Phys.},
}

@Article{xdiag1,
  author    = {Wietek, Alexander and Staszewski, Luke and Ulaga, Martin and Ebert, Paul L. and Karlsson, Hannes and Sarkar, Siddhartha and Shackleton, Leyna and Sinha, Aritra and Diogo Soares, Rafael},
  journal   = {SciPost Phys. Codebases},
  title     = {XDiag: Exact diagonalization for quantum many-body systems},
  year      = {2026},
  pages     = {70},
  doi       = {10.21468/SciPostPhysCodeb.70},
  publisher = {SciPost},
}

@addendum{xdiag2,
  author    = {Wietek, Alexander and Staszewski, Luke and Ulaga, Martin and Ebert, Paul L. and Karlsson, Hannes and Sarkar, Siddhartha and Shackleton, Leyna and Sinha, Aritra and Diogo Soares, Rafael},
  journal   = {SciPost Phys. Codebases},
  title     = {Codebase release 0.4 for XDiag},
  year      = {2026},
  pages     = {70--r0.4},
  doi       = {10.21468/SciPostPhysCodeb.70-r0.4},
  publisher = {SciPost},
}

@Article{itensor1,
  author    = {Fishman, Matthew and White, Steven and Stoudenmire, E. Miles},
  journal   = {SciPost Phys. Codebases},
  title     = {The ITensor Software Library for Tensor Network Calculations},
  year      = {2022},
  pages     = {4},
  doi       = {10.21468/SciPostPhysCodeb.4},
  publisher = {SciPost},
}

@addendum{itensor2,
  author    = {Fishman, Matthew and White, Steven and Stoudenmire, E. Miles},
  journal   = {SciPost Phys. Codebases},
  title     = {Codebase release 0.3 for ITensor},
  year      = {2022},
  pages     = {4--r0.3},
  doi       = {10.21468/SciPostPhysCodeb.4-r0.3},
  publisher = {SciPost},
}

@software{D_Soares_METTSAnalysis_2026,
author = {D. Soares, Rafael and Wietek, Alexander},
license = {MIT},
month = nov,
title = {{METTSAnalysis}},
url = {https://github.com/Rafael-DSoares/METTSAnalysis.jl},
version = {1.0.0},
year = {2026}
}

@Article{Rokhsar1988,
  author    = {Rokhsar, Daniel S. and Kivelson, Steven A.},
  journal   = {Phys. Rev. Lett.},
  title     = {Superconductivity and the Quantum Hard-Core Dimer Gas},
  year      = {1988},
  month     = nov,
  pages     = {2376--2379},
  volume    = {61},
  doi       = {10.1103/PhysRevLett.61.2376},
  issue     = {20},
  numpages  = {0},
  publisher = {American Physical Society},
}

@book{Fradkin_2013, place={Cambridge}, edition={2}, title={Field Theories of Condensed Matter Physics}, publisher={Cambridge University Press}, author={Fradkin, Eduardo}, year={2013}}

@Article{Huse1988,
  author    = {Huse, David A. and Elser, Veit},
  journal   = {Phys. Rev. Lett.},
  title     = {Simple Variational Wave Functions for Two-Dimensional Heisenberg Spin-\textonehalf{} Antiferromagnets},
  year      = {1988},
  month     = jun,
  pages     = {2531--2534},
  volume    = {60},
  doi       = {10.1103/PhysRevLett.60.2531},
  issue     = {24},
  numpages  = {0},
  publisher = {American Physical Society},
}

@Article{Bernu1992,
  author    = {Bernu, B. and Lhuillier, C. and Pierre, L.},
  journal   = {Phys. Rev. Lett.},
  title     = {Signature of N\'eel order in exact spectra of quantum antiferromagnets on finite lattices},
  year      = {1992},
  month     = oct,
  pages     = {2590--2593},
  volume    = {69},
  doi       = {10.1103/PhysRevLett.69.2590},
  issue     = {17},
  numpages  = {0},
  publisher = {American Physical Society},
}

@Article{Capriotti1999,
  author    = {Capriotti, Luca and Trumper, Adolfo E. and Sorella, Sandro},
  journal   = {Phys. Rev. Lett.},
  title     = {Long-Range N\'eel Order in the Triangular Heisenberg Model},
  year      = {1999},
  month     = may,
  pages     = {3899--3902},
  volume    = {82},
  doi       = {10.1103/PhysRevLett.82.3899},
  issue     = {19},
  numpages  = {0},
  publisher = {American Physical Society},
}

@Article{White2007,
  author    = {White, Steven R. and Chernyshev, A. L.},
  journal   = {Phys. Rev. Lett.},
  title     = {Ne\'el Order in Square and Triangular Lattice Heisenberg Models},
  year      = {2007},
  month     = sep,
  pages     = {127004},
  volume    = {99},
  doi       = {10.1103/PhysRevLett.99.127004},
  issue     = {12},
  numpages  = {4},
  publisher = {American Physical Society},
}

@Article{Sugiura2012,
  author    = {Sugiura, Sho and Shimizu, Akira},
  journal   = {Phys. Rev. Lett.},
  title     = {Thermal Pure Quantum States at Finite Temperature},
  year      = {2012},
  month     = jun,
  pages     = {240401},
  volume    = {108},
  doi       = {10.1103/PhysRevLett.108.240401},
  issue     = {24},
  numpages  = {4},
  publisher = {American Physical Society},
}

@Article{Sugiura2013,
  author    = {Sugiura, Sho and Shimizu, Akira},
  journal   = {Phys. Rev. Lett.},
  title     = {Canonical Thermal Pure Quantum State},
  year      = {2013},
  month     = jul,
  pages     = {010401},
  volume    = {111},
  doi       = {10.1103/PhysRevLett.111.010401},
  issue     = {1},
  numpages  = {5},
  publisher = {American Physical Society},
}

@Article{Jakli1994,
  author    = {Jakli{\ifmmode \check{c}\else \v{c}\fi{}}, J. and Prelov{\ifmmode \check{s}\else \v{s}\fi{}}ek, P.},
  journal   = {Phys. Rev. B},
  title     = {Lanczos method for the calculation of finite-temperature quantities in correlated systems},
  year      = {1994},
  month     = feb,
  pages     = {5065(R)--5068(R)},
  volume    = {49},
  doi       = {10.1103/PhysRevB.49.5065},
  issue     = {7},
  numpages  = {0},
  publisher = {American Physical Society},
}

@software{Wietek_METTS_jl_2026,
author = {Wietek, Alexander and Sinha, Aritra and D. Soares, Rafael},
license = {MIT},
month = dec,
title = {{METTS.jl}},
url = {https://github.com/awietek/METTS.jl},
version = {1.0.0-DEV},
year = {2026}
}

@software{direct_loop_qmc,
author = {Todo, Synge},
license = {Apache},
month = feb,
title = {{worms}},
url = {https://github.com/wistaria/worms},
version = {1.1},
year = {2014}
}

@Article{Wietek2024,
  author    = {Wietek, Alexander and Capponi, Sylvain and L{\"a}uchli, Andreas M.},
  title     = {Quantum Electrodynamics in $2+1$ Dimensions as the Organizing Principle of a Triangular Lattice Antiferromagnet},
  doi       = {10.1103/PhysRevX.14.021010},
  issue     = {2},
  pages     = {021010},
  volume    = {14},
  journal   = {Phys. Rev. X},
  month     = apr,
  numpages  = {16},
  publisher = {American Physical Society},
  year      = {2024},
}

@Article{Iqbal2016,
  author    = {Iqbal, Yasir and Hu, Wen-Jun and Thomale, Ronny and Poilblanc, Didier and Becca, Federico},
  title     = {Spin liquid nature in the Heisenberg ${J}_{1}\ensuremath{-}{J}_{2}$ triangular antiferromagnet},
  doi       = {10.1103/PhysRevB.93.144411},
  issue     = {14},
  pages     = {144411},
  volume    = {93},
  journal   = {Phys. Rev. B},
  month     = apr,
  numpages  = {14},
  publisher = {American Physical Society},
  year      = {2016},
}

@Article{Hu2019,
  author    = {Hu, Shijie and Zhu, W. and Eggert, Sebastian and He, Yin-Chen},
  title     = {Dirac Spin Liquid on the Spin-$1/2$ Triangular Heisenberg Antiferromagnet},
  doi       = {10.1103/PhysRevLett.123.207203},
  issue     = {20},
  pages     = {207203},
  volume    = {123},
  journal   = {Phys. Rev. Lett.},
  month     = nov,
  numpages  = {6},
  publisher = {American Physical Society},
  year      = {2019},
}

@Book{Kish1995,
  author    = {Kish, Leslie},
  title     = {Survey sampling},
  isbn      = {0471109495},
  pagetotal = {643},
  publisher = {Wiley},
  series    = {Wiley classics library},
  address   = {New York [u.a.]},
  ppn_gvk   = {278974279},
  year      = {1995},
}

@Book{Fradkin2021,
  author    = {Fradkin, Eduardo},
  publisher = {Princeton University Press},
  title     = {Quantum field theory},
  url   = {https://press.princeton.edu/books/hardcover/9780691149080/quantum-field-theory},
  year      = {2021},
  address   = {Princeton},
  isbn      = {9780691149080},
  pagetotal = {732},
  ppn_gvk   = {1755741537},
  subtitle  = {An integrated approach},
}

@book{DiFrancesco1997,
  title = {Conformal Field Theory},
  ISBN = {9781461222569},
  ISSN = {0938-037X},
  url = {http://dx.doi.org/10.1007/978-1-4612-2256-9},
  DOI = {10.1007/978-1-4612-2256-9},
  journal = {Graduate Texts in Contemporary Physics},
  publisher = {Springer New York},
  author = {Di Francesco,  Philippe and Mathieu,  Pierre and Sénéchal,  David},
  year = {1997}
}

\end{document}


\date{\today}
	
	\title{Supplemental Material to `Continuous Thermal Evolution from Reweighted Minimally Entangled Typical Thermal States'}
	
	\author{Rafael D. Soares}
	\affiliation{Max Planck Institute for the Physics of Complex Systems, N\"{o}thnitzer Stra{\ss}e 38, 01187 Dresden, Germany}
	\author{Alexander Wietek}
	\affiliation{Max Planck Institute for the Physics of Complex Systems, N\"{o}thnitzer Stra{\ss}e 38, 01187 Dresden, Germany}

	\maketitle

	\renewcommand{\thefigure}{S\arabic{figure}}
	\renewcommand*{\citenumfont}[1]{S#1}
	\renewcommand*{\bibnumfmt}[1]{[S#1]}
	
	\newcounter{ssection}
	\stepcounter{ssection}
	
	\setcounter{table}{0}
	\setcounter{page}{1}
	\setcounter{figure}{0}
	\setcounter{equation}{0}
	
	\makeatletter
	\renewcommand{\theequation}{S\arabic{equation}}
	\tableofcontents
	
	\section{Breakdown of Single Temperature Reweighting at Large Temperature Differences}
	\label{appendix:breakdown_single_temperature_reweight}
	
	Here, we derive Eqs.~(8)--(10) of the main text. As originally proposed by Ferrenberg and
	Swendsen~\cite{Ferrenberg1988}, it is possible to sample configurations at a single temperature, $\beta^\star$, and reweight them to obtain results at another set of parameters. More generally, the probability distribution can be reweighted with respect to an arbitrary set of parameters
	$\boldsymbol{\lambda}$ as $p_{\alpha}(\beta, \boldsymbol{\lambda})$. However, while this is
	straightforward in classical Monte Carlo, within C-METTS only reweighting with respect to temperature at a fixed Hamiltonian is computationally efficient. This asymmetry arises because $\beta$ merely
	rescales the imaginary-time evolution operator $e^{-\beta \hat{\mathcal{H}}/2}$, whereas changing
	$\boldsymbol{\lambda}$ modifies the Hamiltonian itself. As Hamiltonians with different couplings
	generally do not commute, each parameter set requires its own imaginary-time evolution of the initial product state.
	
	To establish a regime of validity for single-temperature reweighting, we characterize the variance and bias of the estimator
	\begin{equation}
		\overline{\mathcal{O}}^w_R(\beta) =
		\frac{\sum_{n=1}^{R} w_{\alpha_n}(\beta^\star,\beta)\, \mathcal{O}_{\alpha_n}(\beta)}
		{\sum_{n=1}^{R} w_{\alpha_n}(\beta^\star,\beta)}
		\label{eq:reweighted_average}
	\end{equation}
	in terms of $|\beta-\beta^\star|$. 
	
	The derivation is organized as follows. After introducing the necessary notation, we compute the variance of Eq.~\eqref{eq:reweighted_average}
	to the leading order in $1/R$, expand it around the sampling temperature, bound the resulting penalty by thermal quantities, and determine the window of temperatures in which reweighting is reliable. We then repeat the analysis for the bias and show that it is negligible compared with the statistical error within the same window. Finally, we discuss the assumptions underlying these results.
	
	\subsection{Notation and inter-METTS averages}
	\label{sec:notation}
	
	In the following derivations, we use the abbreviated notation
	$|\psi_\alpha\rangle \equiv |\psi_\alpha(\beta^\star)\rangle$ and
	$\mathcal{H}_\alpha \equiv \mathcal{H}_\alpha(\beta^\star)$ for the METTS and expectation value of the Hamiltonian on it at the
	sampling temperature, respectively. Moreover, it is useful to define the average over the METTS generically, as an average of product-states $\alpha$ with respect to some distribution $q_\alpha$ and the corresponding covariance function between two variables,
	\begin{equation}
		\begin{aligned}
			\mathbb{E}_q[f_\alpha] &\equiv \frac{\sum_\alpha q_\alpha f_\alpha}{\sum_\alpha q_\alpha}, \\
			\operatorname{Cov}_q[f_\alpha,g_\alpha] &\equiv \mathbb{E}_q[f_\alpha g_\alpha]
			- \mathbb{E}_q[f_\alpha]\,\mathbb{E}_q[g_\alpha],
		\end{aligned}
		\label{eq:E_def}
	\end{equation}
	with $\operatorname{Var}_q[f_\alpha] \equiv \operatorname{Cov}_q[f_\alpha,f_\alpha]$. The thermal average at temperature $\beta$ corresponds to
	$\mathbb{E}_\beta[\cdot]$, $\operatorname{Cov}_\beta$, $\operatorname{Var}_\beta$ with
	$q_\alpha = p_\alpha(\beta)$. 
	
	For $f_\alpha=\mathcal{O}_\alpha(\beta)$ the first moment is
	the thermal average, $\mathbb{E}_\beta[\mathcal{O}_\alpha(\beta)] = \langle\hat{\mathcal{O}}\rangle_\beta$.
	In contrast, $\operatorname{Var}_\beta$ and $\operatorname{Cov}_\beta$ describe inter-METTS fluctuations. Being quadratic in the METTS projectors, they differ in general from the thermal variances and depend directly on the collapse basis. This becomes transparent by noting that, with $\mathcal{A}_\alpha = \langle\psi_\alpha|\hat{A}|\psi_\alpha\rangle$ and $\mathcal{B}_\alpha = \langle\psi_\alpha|\hat{B}|\psi_\alpha\rangle$, such averages are expectation values in two copies of the system,
	\begin{equation}
		\mathbb{E}_{\beta^\star}[\mathcal{A}_{\alpha} \mathcal{B}_{\alpha}]
		= \mathrm{Tr}\big[ (\hat{A} \otimes \hat{B})\, \hat{\rho}^{(2)} \big],
		\label{eq:two_copy}
	\end{equation}
	where $\hat{\rho}^{(2)}$ is the two-copy density matrix
	\begin{equation}
		\hat{\rho}^{(2)} = \sum_{\alpha} \frac{p_{\alpha}(\beta^\star)}{\mathcal{Z}(\beta^\star)}\,
		|\psi_{\alpha}\rangle\langle\psi_{\alpha}| \otimes |\psi_{\alpha}\rangle\langle\psi_{\alpha}| .
		\label{eq:rho2}
	\end{equation}
	Note that $\hat{\rho}^{(2)}$ depends explicitly on the collapse basis and it differs from tensor-product of two thermal density matrices, $\hat{\rho}_{\beta^\star}\otimes\hat{\rho}_{\beta^\star}$, with
	\begin{equation}
		\hat{\rho}_{\beta^\star} = \dfrac{e^{-\beta^\star \hat{\mathcal{H}}}}{\mathcal{Z}(\beta^\star)}.
		\label{eq:thermal_density_matrix}
	\end{equation}
	
	\subsection{Variance of the estimator}
	\label{sec:variance}
	
	We first express the statistical error of Eq.~\eqref{eq:reweighted_average} in terms of METTS
	averages and relate it to the effective sample size. For a large effective sample size, the
	numerator and denominator of Eq.~\eqref{eq:reweighted_average} fluctuate weakly around their
	means, and expanding the ratio gives
	\begin{equation}
		\operatorname{Var}\big[\overline{\mathcal{O}}^w_R\big] =
		\frac{1}{R}\,
		\frac{\mathbb{E}_{\beta^\star}\big[w^2_\alpha\,\tilde{\mathcal{O}}^{2}_\alpha\big]}
		{\mathbb{E}_{\beta^\star}[w_\alpha]^2}
		+ O(R^{-2}),
		\label{eq:var_delta}
	\end{equation}
	where $\tilde{\mathcal{O}}_\alpha \equiv \mathcal{O}_\alpha(\beta) - \langle\hat{\mathcal{O}}\rangle_\beta$
	and $w_\alpha \equiv w_\alpha(\beta^\star,\beta)$. In terms of the relative fluctuation
	$\delta\mathcal{O}_\alpha \equiv \tilde{\mathcal{O}}_\alpha/\langle\hat{\mathcal{O}}\rangle_\beta$,
	which requires $\langle\hat{\mathcal{O}}\rangle_\beta \neq 0$, this reads
	\begin{equation}
		\begin{aligned}
			\frac{\operatorname{Var}[\overline{\mathcal{O}}^w_R]}{\langle \hat{\mathcal{O}} \rangle^2_\beta}
			&= \frac{X(\beta^\star,\beta)}{R} + O(R^{-2}), \\
			X(\beta^\star,\beta) &= \frac{\mathcal{Z}^2(\beta^\star)}{\mathcal{Z}^2(\beta)}\,
			\mathbb{E}_{\beta^\star}\big[ (\delta \mathcal{O}_\alpha)^2 \, w_\alpha^2 \big].
		\end{aligned}
		\label{eq:X_def}
	\end{equation}
	
	The $w^2_\alpha$ weighted average can be taken over the auxiliary distribution
	\begin{equation}
		\varrho_\alpha \equiv \frac{p^2_\alpha(\beta)}{p_\alpha(\beta^\star)}
		= p_\alpha(\beta^\star)\, w^2_\alpha,
		\label{eq:rho_def}
	\end{equation}
	with the partition function $\mathcal{Z}_\varrho \equiv \sum_\alpha\varrho_\alpha$. Therefore
	$X(\beta^\star,\beta)$ reduces to
	\begin{equation}
		X(\beta^\star,\beta) = \frac{\mathcal{Z}(\beta^\star)\,\mathcal{Z}_\varrho}{\mathcal{Z}^2(\beta)}\,
		\mathbb{E}_{\varrho}\big[ (\delta \mathcal{O}_\alpha)^2 \big].
		\label{eq:X_rho}
	\end{equation}
	Note that the prefactor is related to the effective sample size defined in the main text,
	\begin{equation}
		\frac{\mathcal{Z}(\beta^\star)\,\mathcal{Z}_\varrho}{\mathcal{Z}^2(\beta)}
		= \frac{\mathbb{E}_{\beta^\star}\big[ w^2_{\alpha} \big]}
		{\mathbb{E}_{\beta^\star}\big[ w_{\alpha} \big]^2}.
		\label{eq:ratios_partitions}
	\end{equation}
	Therefore, for large $R$, the effective sample size converges to
	\begin{equation}
		R_{\mathrm{eff}} = \frac{\left(\sum_n w_{\alpha_n}\right)^2}{\sum_n w^2_{\alpha_n}}
		\;\rightarrow\; R\,\frac{\mathcal{Z}^2(\beta)}{\mathcal{Z}(\beta^\star)\,\mathcal{Z}_\varrho}.
		\label{eq:Reff}
	\end{equation}
	The ratio of partition functions in Eq.~\eqref{eq:ratios_partitions} corresponds to the penalty paid for reweighting, and in the remainder of this section, we characterize its behavior.
	
	\subsubsection{Expansion around the sampling temperature}
	We now study Eq.~\eqref{eq:ratios_partitions} in the vicinity of the sampling temperature by
	expanding it in powers of $\Delta\beta\equiv\beta-\beta^\star$. It is simpler to work with the
	logarithm of Eq.~\eqref{eq:ratios_partitions}. First, we compute within a single METTS the dependence of the relative weight,
	\begin{equation}
		\ln w_\alpha = -\Delta\beta\,\mathcal{H}_\alpha + \frac{(\Delta\beta)^2}{2}\,v_\alpha
		+ O\big((\Delta\beta)^3\big),
		\label{eq:lnw}
	\end{equation}
	where
	\begin{equation}
		v_\alpha = \langle\psi_\alpha|\hat{\mathcal{H}}^2|\psi_\alpha\rangle - \mathcal{H}^2_\alpha
		= \big\|(\hat{\mathcal{H}}-\mathcal{H}_\alpha)|\psi_\alpha\rangle\big\|^2 \geq 0.
		\label{eq:v_def}
	\end{equation}
	Here, $v_\alpha$ is the energy variance within a single METTS. Therefore, for an arbitrary power $n$
	\begin{equation}
		\begin{aligned}
			\ln \mathbb{E}_{\beta^\star}[w^n_\alpha] ={}&
			-n\,\Delta\beta\,\langle\hat{\mathcal{H}}\rangle_{\beta^\star}
			+ \frac{n\,(\Delta\beta)^2}{2}\,\mathbb{E}_{\beta^\star}[v_\alpha] \\
			&+ \frac{n^2(\Delta\beta)^2}{2}\,\operatorname{Var}_{\beta^\star}[\mathcal{H}_\alpha]
			+ O\big((\Delta\beta)^3\big).
		\end{aligned}
		\label{eq:lnEwn}
	\end{equation}
	To compute the logarithm of Eq.~\eqref{eq:ratios_partitions}, we subtract the $n=2$ term with the square of the $n=1$ giving,
	\begin{equation}
		\ln \frac{\mathcal{Z}(\beta^\star)\,\mathcal{Z}_\varrho}{\mathcal{Z}^2(\beta)}
		= (\Delta\beta)^2\,\operatorname{Var}_{\beta^\star}[\mathcal{H}_\alpha]
		+ O\big((\Delta\beta)^3\big),
		\label{eq:lnK}
	\end{equation}
	with
	$\operatorname{Var}_{\beta^\star}[\mathcal{H}_\alpha] = \mathbb{E}_{\beta^\star}[\mathcal{H}^2_\alpha]
	- \langle\hat{\mathcal{H}}\rangle^2_{\beta^\star}$. Note that the intra-METTS variance cancels in this equation and only the inter-METTS term contributes.
	
	\subsubsection{Thermal bounds and the quantum heat capacity}
	The penalty in Eq.~\eqref{eq:lnK} depends on $\mathbb{E}_{\beta^\star}[\mathcal{H}^2_\alpha]$,
	which is calculated from the two-copy density matrix of Eq.~\eqref{eq:two_copy}.  Therefore, it is not a functional of the thermal density matrix (Eq.~\eqref{eq:thermal_density_matrix}), and, it depends explicitly on how the thermal density matrix is decomposed into pure states. Nevertheless, it is bounded by linear observables in the density matrix. Averaging
	$v_\alpha \geq 0$ over $\alpha$ gives the upper bound, and the non-negativity of
	$\operatorname{Var}_{\beta^\star}[\mathcal{H}_\alpha]$ gives the lower bound:
	\begin{equation}
		\langle\hat{\mathcal{H}}^2\rangle_{\beta^\star}
		\;\geq\; \mathbb{E}_{\beta^\star}[\mathcal{H}^2_\alpha]
		\;\geq\; \langle\hat{\mathcal{H}}\rangle^2_{\beta^\star},
		\label{eq:metts_bound}
	\end{equation}
	or equivalently
	$0 \leq \operatorname{Var}_{\beta^\star}[\mathcal{H}_\alpha]
	\leq \langle\hat{\mathcal{H}}^2\rangle_{\beta^\star}-\langle\hat{\mathcal{H}}\rangle^2_{\beta^\star}$.
	The thermal energy variance thus splits into an intra-METTS part,
	$\mathbb{E}_{\beta^\star}[v_\alpha]$, and an inter-METTS part,
	$\operatorname{Var}_{\beta^\star}[\mathcal{H}_\alpha]$, and only the latter penalizes reweighting.
	In terms of the specific heat
	$C(\beta^\star) = \beta^{\star2}\big(\langle\hat{\mathcal{H}}^2\rangle_{\beta^\star}
	-\langle\hat{\mathcal{H}}\rangle^2_{\beta^\star}\big)$
	and the basis-dependent quantum heat capacity~\cite{Stoudenmire2010}
	$C^{(q)}(\beta^\star) \equiv \beta^{\star2}\,\mathbb{E}_{\beta^\star}[v_\alpha]$,
	\begin{equation}
		\frac{\mathcal{Z}(\beta^\star)\,\mathcal{Z}_\varrho}{\mathcal{Z}^2(\beta)}
		\simeq \exp\!\left[\big(C(\beta^\star)-C^{(q)}(\beta^\star)\big)
		\left(\frac{\Delta\beta}{\beta^\star}\right)^{\!2}\right],
		\label{eq:metts_validity}
	\end{equation}
	where Eq.~\eqref{eq:metts_bound} is equivalent to $0 \leq C^{(q)} \leq C$.
	
	\subsubsection{Optimal collapse basis}
	Equation~\eqref{eq:metts_validity} identifies the condition that minimizes the reweighting penalty. This corresponds to an ensemble of METTS states that satisfies $\mathcal{H}_\alpha = \langle\hat{\mathcal{H}}\rangle_{\beta^\star}$ for all
	$\alpha$. This is satisfied in two cases. The first corresponds to a collapse basis that is mutually unbiased with respect to the energy eigenbasis, $|\langle m|\sigma_\alpha\rangle|^2 = 1/D$. Then
	$p_\alpha(\beta) = \mathcal{Z}(\beta)/D$ for all $\alpha$ and $\beta$, $w_\alpha$ is
	independent of $\alpha$, and the prefactor is exactly one for all orders in $\Delta\beta$. We
	construct an explicit example in Sec.~\ref{sec:classical_example}. An analogous situation arises at low temperature, where
	METTS obtained from product states converge to a common ground state,
	so that $\operatorname{Var}_{\beta^\star}[\mathcal{H}_\alpha]\to 0$.
	
	\subsubsection{Comparison with classical Monte Carlo}
	We compare the METTS reweighting penalty with the one from classical Monte Carlo. In this case, the sampling is done on an energy eigenbasis and the previous quantities reduce to
	\begin{equation}
		\begin{aligned}
			p_\alpha(\beta) &= e^{-\beta E_\alpha}, &&\mathcal{O}_\alpha(\beta) = \mathcal{O}_\alpha, \\
			v_\alpha &= 0, &&\varrho_\alpha = e^{-\beta_2E_\alpha}, 
		\end{aligned}
	\end{equation} 
	with $\beta_2 \equiv 2\beta-\beta^\star$ and $\mathcal{Z}_\varrho = \mathcal{Z}(\beta_2)$.
	As $\beta^\star$ and $\beta_2$ lie symmetrically around $\beta$,
	\begin{equation}
		\begin{aligned}
			\ln \frac{\mathcal{Z}(\beta^\star)\,\mathcal{Z}(\beta_2)}{\mathcal{Z}^2(\beta)}
			&= \ln\mathcal{Z}(\beta-\Delta\beta) + \ln\mathcal{Z}(\beta+\Delta\beta) \\
			&\quad - 2\ln\mathcal{Z}(\beta) \\
			&= C(\beta)\left(\frac{\Delta\beta}{\beta}\right)^{\!2} + O\big((\Delta\beta)^4\big),
		\end{aligned}
		\label{eq:classical_mcmc_reweighting}
	\end{equation}
	which agrees with Eq.~\eqref{eq:metts_validity} with $C^{(q)}=0$ .
	Notably, the classical penalty saturates the upper bound of Eq.~\eqref{eq:metts_bound}, as in the eigenbasis all energy fluctuations are inter-sample fluctuations. Within METTS this is the worst case possible.
	
	\subsubsection{Regime of validity}
	We finally determine the range of $\Delta\beta$ in which Eq.~\eqref{eq:metts_validity} can be trusted and reweighting is controlled. The cumulants entering the expansion of Eq.~\eqref{eq:lnK} are typically extensive, so that the $k$-th order term scales as $N(\Delta\beta)^k$. A small relative
	temperature difference, $|\Delta\beta|/\beta^\star \ll 1$, therefore controls the ratio of successive orders but not their absolute size. At fixed $\Delta\beta$ the truncation error grows with $N$. Since $\mathcal{Z}(\beta^\star)\,\mathcal{Z}_\varrho/\mathcal{Z}^2(\beta)\simeq R/R_{\rm eff}\geq 1$, the safe reweighting regime corresponds to
	$\ln[\mathcal{Z}(\beta^\star)\,\mathcal{Z}_\varrho/\mathcal{Z}^2(\beta)] \lesssim O(1)$, i.e.,
	\begin{equation}
		\frac{|\Delta\beta|}{\beta^\star}
		\lesssim \big[C(\beta^\star) - C^{(q)}(\beta^\star)\big]^{-1/2}.
		\label{eq:validity_window}
	\end{equation}
	In this regime, the third-order correction to Eq.~\eqref{eq:metts_validity} is $O(N^{-1/2})$, and the Gaussian form of
	Eq.~\eqref{eq:metts_validity} becomes asymptotically exact for large $N$. Outside it, the ratio of the partition functions grows exponentially with $N$ and the estimator is unusable. Notably, compared with classical Monte Carlo, the window is enlarged by the factor $[C(\beta^\star)/(C(\beta^\star)-C^{(q)}(\beta^\star))]^{1/2}$. The sample to sample fluctuation is replaced by the fluctuations on the state itself.

	\subsection{Bias of the estimator}
	\label{sec:bias}
	
	Being a ratio of two random sums, the estimator of Eq.~\eqref{eq:reweighted_average} is also
	biased at finite $R$. To quantify this bias, we write
	$\overline{\mathcal{O}}^w_R = \mathcal{N}_R/\mathcal{D}_R$, where $\mathcal{N}_R$ and
	$\mathcal{D}_R$ are the numerator and denominator of Eq.~\eqref{eq:reweighted_average} divided
	by $R$. Their means are
	$\mu_{\mathcal N} = \mathbb{E}_{\beta^\star}[w_\alpha\mathcal{O}_\alpha(\beta)]$ and
	$\mu_{\mathcal D} = \mathbb{E}_{\beta^\star}[w_\alpha]$, with
	$\mu_{\mathcal N}/\mu_{\mathcal D} = \langle\hat{\mathcal{O}}\rangle_\beta$. For
	$R_{\mathrm{eff}} \gg 1$ both fluctuate weakly around their means, and expanding the ratio to
	second order in the fluctuations,
	\begin{equation}
		\begin{aligned}
			\mathbb{E}\big[\overline{\mathcal{O}}^w_R\big]
			={}& \frac{\mu_{\mathcal N}}{\mu_{\mathcal D}}
			- \frac{\operatorname{Cov}[\mathcal{N}_R,\mathcal{D}_R]}{\mu^2_{\mathcal D}} \\
			&+ \frac{\mu_{\mathcal N}\,\operatorname{Var}[\mathcal{D}_R]}{\mu^3_{\mathcal D}} + O(R^{-2}).
		\end{aligned}
	\end{equation}
	For uncorrelated samples,
	\begin{equation}
		\begin{aligned}
			\operatorname{Cov}[\mathcal{N}_R,\mathcal{D}_R]
			&= R^{-1}\operatorname{Cov}_{\beta^\star}\big[w_\alpha\mathcal{O}_\alpha(\beta),w_\alpha\big],\\
			\operatorname{Var}[\mathcal{D}_R] &= R^{-1}\operatorname{Var}_{\beta^\star}[w_\alpha],
		\end{aligned}
	\end{equation}
	which gives
	\begin{equation}
		\mathrm{Bias}\big[\overline{\mathcal{O}}^w_R\big]
		= -\frac{1}{R}\,
		\frac{\mathbb{E}_{\beta^\star}\big[w^2_\alpha\,\tilde{\mathcal{O}}_\alpha\big]}
		{\mathbb{E}_{\beta^\star}[w_\alpha]^2}
		+ O(R^{-2}),
		\label{eq:bias_delta}
	\end{equation}
	where $\mathrm{Bias}[\overline{\mathcal{O}}^w_R] \equiv \mathbb{E}[\overline{\mathcal{O}}^w_R]
	- \langle\hat{\mathcal{O}}\rangle_\beta$. Compared with Eq.~\eqref{eq:var_delta}, the bias
	involves the first instead of the second moment of $\tilde{\mathcal{O}}_\alpha$ under
	the same weights. Following the same steps as for the variance, we find
	\begin{equation}
		\mathrm{Bias}\big[\overline{\mathcal{O}}^w_R\big]
		= -\frac{1}{R_{\mathrm{eff}}}\,\mathbb{E}_\varrho\big[\tilde{\mathcal{O}}_\alpha\big]
		+ O(R^{-2}).
		\label{eq:bias_rho}
	\end{equation}
	The bias therefore carries the same penalty as the variance, but it is proportional to
	the shift $\mathbb{E}_\varrho[\tilde{\mathcal{O}}_\alpha]$ of the $\varrho$-average,
	which vanishes at $\Delta\beta = 0$.
	
	\subsubsection{Expansion around the sampling temperature}
	To see how large this shift is, we expand it in $\Delta\beta$. Writing
	$\mathbb{E}_\varrho[\mathcal{O}_\alpha(\beta)]
	= \mathbb{E}_{\beta^\star}[w^2_\alpha\mathcal{O}_\alpha(\beta)]/\mathbb{E}_{\beta^\star}[w^2_\alpha]$
	and $\langle\hat{\mathcal{O}}\rangle_\beta = \mu_{\mathcal N}/\mu_{\mathcal D}$, and using
	Eq.~\eqref{eq:lnw} to first order, gives
	\begin{equation}
		\mathbb{E}_\varrho\big[\tilde{\mathcal{O}}_\alpha\big]
		= -\Delta\beta\,\operatorname{Cov}_{\beta^\star}\big[\mathcal{H}_\alpha,\mathcal{O}_\alpha(\beta)\big]
		+ O\big((\Delta\beta)^2\big).
		\label{eq:shift}
	\end{equation}
	Following Eq.~\eqref{eq:E_def}, the covariance is
	\begin{equation}
		\begin{aligned}
			\operatorname{Cov}_{\beta^\star}\big[\mathcal{H}_\alpha,\mathcal{O}_\alpha(\beta)\big]
			={}& \mathbb{E}_{\beta^\star}\big[\mathcal{H}_\alpha\,\mathcal{O}_\alpha(\beta)\big] \\
			&- \langle\hat{\mathcal{H}}\rangle_{\beta^\star}\,
			\mathbb{E}_{\beta^\star}\big[\mathcal{O}_\alpha(\beta)\big],
		\end{aligned}
		\label{eq:cov_def}
	\end{equation}
	i.e., the covariance, over the METTS ensemble at the sampling temperature, between the energy of each METTS at $\beta^\star$ and the observable measured on the same state evolved to $\beta$. Like $\operatorname{Var}_{\beta^\star}[\mathcal{H}_\alpha]$, this is an inter-METTS quantity: it depends on the collapse basis and differs in general from the thermal covariance.
	Combining Eqs.~\eqref{eq:bias_rho} and \eqref{eq:shift}, we obtain
	\begin{equation}
		\mathrm{Bias}\big[\overline{\mathcal{O}}^w_R\big] \simeq
		\frac{\Delta\beta}{R_{\mathrm{eff}}}\,
		\operatorname{Cov}_{\beta^\star}\big[\mathcal{H}_\alpha,\mathcal{O}_\alpha(\beta)\big].
		\label{eq:bias_leading}
	\end{equation}
	
	\subsubsection{Limiting cases}
	As for the variance, the bias vanishes for a collapse
	basis mutually unbiased with respect to the energy eigenbasis. Here, $w_\alpha$ is independent of
	$\alpha$ and cancels in the estimator, so the estimator is exactly unbiased for any $R$.
	
	In the classical limit the covariance in Eq.~\eqref{eq:cov_def} is the thermal one, and since
	$\langle\hat{\mathcal{O}}\rangle_{\beta^\star} - \langle\hat{\mathcal{O}}\rangle_\beta
	\simeq \Delta\beta\,\operatorname{Cov}_{\beta}[\hat{\mathcal{H}},\hat{\mathcal{O}}]$,
	Eq.~\eqref{eq:bias_leading} becomes
	\begin{equation}
		\mathrm{Bias}\big[\overline{\mathcal{O}}^w_R\big] \simeq
		\frac{1}{R_{\mathrm{eff}}}\big(\langle\hat{\mathcal{O}}\rangle_{\beta^\star}
		-\langle\hat{\mathcal{O}}\rangle_\beta\big).
	\end{equation}
	Hence, at finite $R$ the estimate is pulled toward its value at the sampling temperature.
	
	\subsubsection{Bias versus variance}
	Finally, we compare the bias with the variance to determine which dominates the error of the
	estimator,
	\begin{equation}
		\begin{aligned}
			\frac{\mathrm{Bias}^2\big[\overline{\mathcal{O}}^w_R\big]}{\operatorname{Var}\big[\overline{\mathcal{O}}^w_R\big]}
			&\lesssim \frac{(\Delta\beta)^2}{R_{\mathrm{eff}}}\,
			\frac{\operatorname{Cov}^2_{\beta^\star}\big[\mathcal{H}_\alpha,\mathcal{O}_\alpha(\beta)\big]}
			{\operatorname{Var}_{\beta^\star}\big[\mathcal{O}_\alpha(\beta)\big]} \\
			&\leq \frac{(\Delta\beta)^2\,\operatorname{Var}_{\beta^\star}[\mathcal{H}_\alpha]}{R_{\mathrm{eff}}} \\
			&\simeq \frac{C(\beta^\star)-C^{(q)}(\beta^\star)}{R_{\mathrm{eff}}}
			\left(\frac{\Delta\beta}{\beta^\star}\right)^{\!2},
		\end{aligned}
		\label{eq:bias_vs_var}
	\end{equation}
	where we have used that
	$\operatorname{Var}[\overline{\mathcal{O}}^w_R] = R^{-1}_{\mathrm{eff}}\,
	\mathbb{E}_\varrho[\tilde{\mathcal{O}}^{2}_\alpha] \geq R^{-1}_{\mathrm{eff}}\,
	\operatorname{Var}_\varrho\big[\mathcal{O}_\alpha(\beta)\big]$, that to leading order
	$\operatorname{Var}_\varrho \simeq \operatorname{Var}_{\beta^\star}$, and the Cauchy--Schwarz inequality
	together with Eq.~\eqref{eq:lnK}. Within the window of Eq.~\eqref{eq:validity_window} the
	numerator of the last line is $O(1)$, so the bias is negligible as soon as
	$R_{\mathrm{eff}} \gg 1$, which the expansion of the ratio already requires.

	\subsection{Assumptions and limitations}
	\label{sec:assumptions}
	
	The results above rest on several assumptions. First, the samples are uncorrelated. Second,
	$R_{\mathrm{eff}} \gg 1$, so that the $O(R^{-2})$ terms in Eqs.~\eqref{eq:var_delta} and
	\eqref{eq:bias_delta} are negligible. Third, $\Delta\beta$ lies within the window of
	Eq.~\eqref{eq:validity_window}, where the Gaussian form of Eq.~\eqref{eq:metts_validity} is
	controlled. Fourth, and most importantly, the ratio of partition functions in
	Eq.~\eqref{eq:ratios_partitions} quantifies only the loss of effective samples, with the actual the error also
	including the $\varrho$-weighted fluctuation of $\mathcal{O}_\alpha(\beta)$, which is itself basis
	dependent. A collapse basis that minimizes the penalty therefore need not minimize the error for
	a given observable.
	
	\begin{figure}[t]
		\centering
		\includegraphics{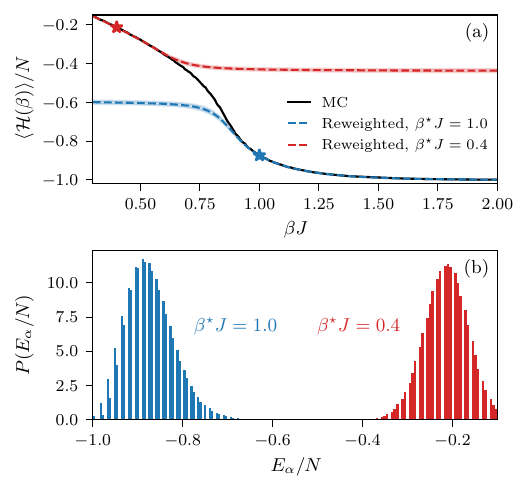}
		\caption{Reweighting for the classical two-dimensional Ising model. (a) Canonical energy as
			a function of the inverse temperature and (b) histogram of the sampled energies at
			$\beta^\star J=1$ and $\beta^\star J=0.4$.}
		\label{fig:classical_mcmc_vs_metts}
	\end{figure}
	
	\section{Single-Temperature Reweighting Classical Model}
\label{sec:classical_example}
	We illustrate the limitations of single-temperature reweighting with the two-dimensional classical Ising model on the square lattice with $N=L^2$ spins,
	\begin{equation}
		\hat{\mathcal{H}} = \dfrac{J}{2}\sum_{\langle i,j \rangle}\hat{\sigma}^z_i\hat{\sigma}^z_j .
	\end{equation}
	We first discuss single-temperature reweighting in classical Monte Carlo, and then show that METTS collapsed on the $X$ basis gives the exact temperature dependence from a single sample.

	\subsection{Reweighting in classical Monte Carlo}

	\begin{figure}[t]
		\centering
		\includegraphics{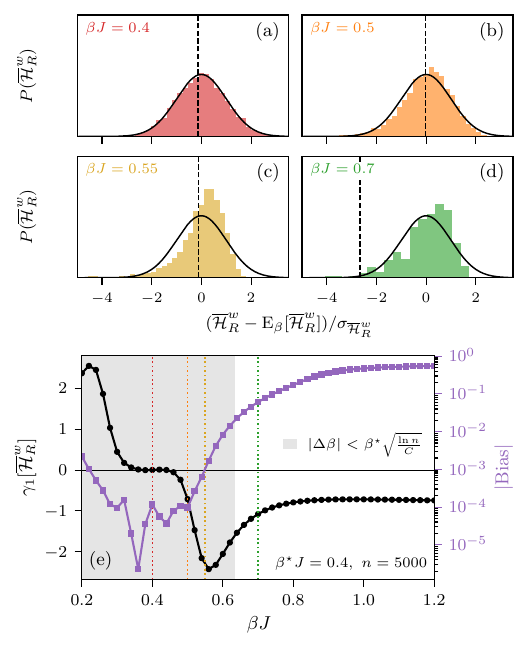}
		\caption{Statistics of the reweighted estimator for the energy in the classical two-dimensional Ising model. (a)-(d) Distribution of the sample-mean estimator in Eq.~\eqref{eq:reweighted_average} at different temperatures. The dashed black line is the canonical energy from a Monte Carlo simulation done at the target temperature. (e) Skewness and bias as a function of the inverse temperature. In all panels the sampling temperature is $\beta^\star J = 0.4$.}
		\label{fig:classical_mcmc_vs_metts2}
	\end{figure}

	Fig.~\ref{fig:classical_mcmc_vs_metts} shows the expectation value of the energy as a function of temperature, computed with classical Monte Carlo independently at each temperature on a $16\times 16$ lattice. We also perform single-temperature reweighting of the classical Monte Carlo samples at two distinct sampling temperatures, $\beta^\star J = 1$ and $\beta^\star J = 0.4$. As shown in Fig.~\ref{fig:classical_mcmc_vs_metts}(a), the reweighted curves remain accurate only within a limited range of inverse temperatures around the sampling point. As the target inverse temperature moves away from the sampling one, the results become increasingly biased. This behavior can be understood from the energy histograms of the sampled configurations, shown in Fig.~\ref{fig:classical_mcmc_vs_metts}(b). The lack of overlap between the histograms indicates that configurations relevant at the target temperature are poorly represented or entirely absent from the sampled ensemble, leading to the systematic errors observed in panel~(a). Thus, reliable single-temperature reweighting in classical Monte Carlo requires sufficient overlap between the energy distributions at the sampling and target temperatures, as expressed by Eq.~\eqref{eq:classical_mcmc_reweighting}.

	To quantify this, we examine the statistics of the sample-mean estimator in Eq.~\eqref{eq:reweighted_average}. Fig.~\ref{fig:classical_mcmc_vs_metts2} shows the distribution of this estimator, computed from samples generated at $\beta^\star J = 0.4$ and reweighted to different target temperatures. As shown in panel~(a), at the sampling temperature the estimator obeys the central limit theorem and follows a Gaussian distribution. In contrast, as $|\beta - \beta^\star|$ increases, the distribution of the estimator departs from the central-limit behavior and becomes skewed. As the distribution of the reweighting factors develops heavy tails, the variance of the sample mean no longer provides a reliable error estimate. The configurations that dominate the true statistical error are rarely sampled, so the sample variance can severely underestimate it. Moreover, the exact canonical expectation value lies away from the bulk of the sampled distribution, signaling that the Markov chain does not explore the configurations that dominate the target ensemble. In panel~(e), we show the skewness of the distribution,
	\begin{equation}
		\gamma_1 = \frac{\sum_r (\overline{\mathcal{O}}^w_{R} - \langle \overline{\mathcal{O}}^w_{R} \rangle)^3 \, P(\overline{\mathcal{O}}^w_{R})}{\sigma^3},
	\end{equation}
	where $P(\overline{\mathcal{O}}^w_{R})$ is the distribution of the sample-mean estimator with $R$ samples and $\sigma$ is its standard deviation, together with the bias, as functions of the inverse temperature. Near the sampling temperature, the bias lies within the statistical noise of the Monte Carlo simulation and the skewness vanishes, consistent with a Gaussian distribution of the estimator. As $\beta$ moves away from $\beta^\star$, the bias grows and the skewness becomes finite. The skewness is positive for $\beta < \beta^\star$, since configurations with energies above the sampled average carry more weight at higher temperatures, and negative for $\beta > \beta^\star$, where the low-energy tail acquires more weight.

	\subsection{METTS in the $X$ basis}

	While reweighting in classical Monte Carlo is ultimately bounded by Eq.~\eqref{eq:classical_mcmc_reweighting}, the situation is different for METTS. For this model, the METTS sample-to-sample variance is zero when collapsing on the $X$ basis, which makes reweighting exact at all temperatures. This is because the $X$ basis is mutually unbiased with respect to the energy eigenbasis $\{|\{\sigma_i\}\rangle\}$, so that both the weights and the observables diagonal in that basis are sample independent,
	\begin{equation}
		\dfrac{p_{\alpha}(\beta)}{\mathcal{Z}(\beta)}=\frac{1}{2^N}, \quad \mathcal{O}_{\alpha} (\beta) = \frac{\sum_{\{\sigma_i\}} \mathcal{O}_{\{\sigma_i\}} e^{-\beta E_{\sigma}}}{\mathcal{Z}(\beta)}.
	\end{equation}
	Therefore, the sample-to-sample variation of any diagonal observable is zero, and a single sample is enough to obtain the exact temperature dependence,
	\begin{equation}
		\langle \psi_{\alpha} (\beta)| \hat{\mathcal{O}}| \psi_{\alpha} (\beta)\rangle = \dfrac{\sum_{\{\sigma_i\}} \mathcal{O}_{\{\sigma_i\}} e^{-\beta E_{\sigma}}}{\mathcal{Z}(\beta)},
	\end{equation}
    Of course, this is a statement about the exact METTS wave functions, as in practice the bond dimension required to represent these states does not allow us to reach the $16\times 16$ state with a tensor-network. In direct connection with Eq.~\eqref{eq:metts_bound}, we have
	\begin{equation}
		\mathbb{E}_{\beta^\star}[\mathcal{H}^2_{\alpha} (\beta^\star)] =  \left(\dfrac{\sum_{\{\sigma_i\}} E_{\sigma}\, e^{-\beta^\star E_{\sigma}}}{\mathcal{Z}(\beta^\star)}\right)^2=\langle \hat{\mathcal{H}} \rangle^2_{\beta^\star}.
	\end{equation}

	In this special case, the METTS wave functions are Rokhsar--Kivelson (RK) states~\cite{Rokhsar1988}, up to a product-state-dependent sign structure. Writing the $\hat{\sigma}^x$-basis product states as $|\sigma_\alpha\rangle = \hat{\sigma}^z_{\alpha}|+\rangle^{\otimes N}$, with $|\pm\rangle$ the eigenstates of $\hat{\sigma}^x_i$ and $\hat{\sigma}^z_{\alpha}$ the product of the local $\hat{\sigma}^z_i$ operators acting on the sites where the product state is along $|-\rangle$, i.e., $\hat{\sigma}^z_{\alpha}=\prod_{i:\,\alpha_i=-}\hat{\sigma}^z_i$, we obtain
	\begin{equation}
		|\psi_{\alpha}(\beta)\rangle = \hat{\sigma}^z_{\alpha}\,|\psi_{\rm RK}(\beta)\rangle,
	\end{equation}
	where the RK state is
	\begin{equation}
		|\psi_{\rm RK}(\beta)\rangle = \sum_{\{\sigma_i\}} \dfrac{e^{-\beta E_{\sigma}/2}}{\sqrt{\mathcal{Z}(\beta)}}\, |\{\sigma_i\} \rangle.
	\end{equation}
	The amplitudes $|\langle \{\sigma_i\}|\psi_{\alpha}(\beta)\rangle|^2 = e^{-\beta E_{\sigma}}/\mathcal{Z}(\beta)$ are independent of $\alpha$, which is the origin of the sample independence above, while the states themselves are not, differing by the signs induced by $\hat{\sigma}^z_{\alpha}$. These signs are essential. If all METTS were the same RK state, the ensemble average would be the pure state $|\psi_{\rm RK}\rangle\langle\psi_{\rm RK}|$ rather than the thermal density matrix. Instead, the average over $\alpha$ dephases the RK state in the $\hat{\sigma}^z$ basis,
	\begin{equation}
		\begin{aligned}
			\hat{\rho}^{(1)} &= \frac{1}{2^N}\sum_{\alpha} \hat{\sigma}^z_{\alpha}\, |\psi_{\rm RK}\rangle\langle\psi_{\rm RK}|\, \hat{\sigma}^z_{\alpha} \\
			&= \sum_{\{\sigma_i\}} \frac{e^{-\beta E_{\sigma}}}{\mathcal{Z}(\beta)}\, |\{\sigma_i\}\rangle\langle\{\sigma_i\}| \\
			&= \hat{\rho}_{\beta}.
		\end{aligned}
	\end{equation}
	Moreover, the two-copy state of Eq.~\eqref{eq:two_copy} coincides with the double-copy thermal state only in its diagonal part,
	\begin{equation}
		(\Phi\otimes\Phi)\,\hat{\rho}^{(2)} =  \hat{\rho}_{\beta} \otimes \hat{\rho}_{\beta},
	\end{equation}
	where $\Phi$ denotes the dephasing super-operator in the $\hat{\sigma}^z$ basis,
	\begin{equation}
		\Phi (\hat{\rho}) = \sum_{\{\sigma_i\}} |\{\sigma_i\}\rangle\langle\{\sigma_i\}|\,\hat{\rho}\,|\{\sigma_i\}\rangle\langle\{\sigma_i\}| .
	\end{equation}
	Both density matrices give the same expectation values for observables diagonal in the $\hat{\sigma}^z$ basis, while the full operator identity does not hold. For instance, $\mathbb{E}_{\beta}\big[\langle \hat{\sigma}^x_i\rangle_{\psi_\alpha}^2\big] = \langle e^{-\beta \Delta E_i/2}\rangle_{\beta}^2$, with $\Delta E_i$ the energy cost of flipping spin $i$, while $\langle \hat{\sigma}^x_i\rangle_{\beta}^2 = 0$.
	
	\section{Derivation of the MBAR equations}
	\label{app:mbar}
	
	We derive the MBAR equations presented in the main text with the METTS ensemble in
	mind. The derivation closely follows Refs.~\cite{Chodera2008,shirts2017reweightingmixturedistributionbetter}.
	Suppose we have performed $M$ independent METTS simulations at $M$ distinct
	inverse sampling temperatures $\beta^\star_k$, $k = 1,\dots,M$, and collected
	$R_k$ product states from simulation $k$, for a total of
	$R = \sum_{k=1}^{M} R_k$ samples. In METTS, product states at $\beta^\star_k$ are sampled with the canonical weight
	\begin{equation}
		P_\alpha(\beta^\star_k) = \frac{p_\alpha(\beta^\star_k)}{\mathcal{Z}(\beta^\star_k)}
		= p_\alpha(\beta^\star_k)\, e^{f_k},
	\end{equation}
	where $f(\beta) = -\ln \mathcal{Z}(\beta)$ is the reduced free energy and
	$f_k \equiv f(\beta^\star_k)$. We denote by $\alpha_{r,k}$, $r = 1,\dots,R_k$,
	the product states sampled at $\beta^\star_k$. When the simulation a sample
	originates from is irrelevant, we label the pooled samples as $\alpha_n$,
	$n = 1,\dots,R$, so that $\sum_{n=1}^{R} \equiv \sum_{k=1}^{M}\sum_{r=1}^{R_k}$.
	
	\subsection{Reweighting from a mixture ensemble}
	
	To reweight collectively from all samples, we pool them into a single ensemble.
	The pooled samples can be regarded as drawn from a mixture distribution: a
	simulation $k$ is chosen with probability $R_k/R$, and a product state is then
	drawn with its canonical weight at $\beta^\star_k$. The probability of a
	product state $\alpha$ in this mixture ensemble is therefore
	\begin{equation}
		\pi_\alpha = \sum_{k=1}^{M} \frac{R_k}{R}\, P_\alpha(\beta^\star_k)
		= \frac{1}{R} \sum_{k=1}^{M} R_k\, p_\alpha(\beta^\star_k)\, e^{f_k} .
		\label{eq:mixed_ensemble}
	\end{equation}
	The expectation value of an observable at an arbitrary inverse temperature
	$\beta$ follows from importance sampling with respect to $\pi_\alpha$,
	\begin{equation}
		\begin{aligned}
			\langle \hat{\mathcal{O}} \rangle_\beta
			&= \sum_\alpha P_\alpha(\beta)\, \mathcal{O}_\alpha(\beta)\\
			&= \sum_\alpha \pi_\alpha
			\left( \frac{p_\alpha(\beta)\, e^{f(\beta)}}
			{\sum_{k=1}^{M} \frac{R_k}{R}\, p_\alpha(\beta^\star_k)\, e^{f_k}} \right)
			\mathcal{O}_\alpha(\beta),
		\end{aligned}
	\end{equation}
	where $\mathcal{O}_\alpha(\beta)$ is the METTS estimate of the observable
	associated with product state $\alpha$. Replacing the average over $\pi_\alpha$
	by the sample mean over the pooled samples yields the estimator
	\begin{equation}
		\begin{aligned}
			\overline{\mathcal{O}}^W(\beta) &= \dfrac{1}{R}\sum_{n=1}^{R} W_n(\beta)\, \mathcal{O}_{\alpha_n}(\beta),\\
			W_\alpha(\beta) &= \frac{R\;p_\alpha(\beta)\, e^{f(\beta)}}
			{\sum_{k=1}^{M} R_k\, p_\alpha(\beta^\star_k)\, e^{f_k}} .
		\end{aligned}
		\label{eq:mbar_weights}
	\end{equation}
	where $W_n(\beta)\equiv W_{\alpha_n}(\beta)$ is the importance weight of the $n$-th sample with respect to $\pi_\alpha$. This estimator cannot be used directly, because the free energies $f_k$ are
	unknown. They are fixed by normalization, setting
	$\hat{\mathcal{O}} \rightarrow \mathbb{I}$, so that $R^{-1}\sum_n W_n(\beta) = 1$, gives
	\begin{equation}
		e^{-f(\beta)} = \sum_{n=1}^{R}
		\frac{p_{\alpha_n}(\beta)}{\sum_{k=1}^{M} R_k\, p_{\alpha_n}(\beta^\star_k)\, e^{f_k}} .
		\label{eq:mbar}
	\end{equation}
	Evaluating Eq.~\eqref{eq:mbar} at $\beta = \beta^\star_j$ for $j = 1,\dots,M$
	yields a closed set of $M$ coupled equations for the $f_j$, which we solve by
	fixed-point iteration. Once the $f_k$ are known, Eqs.~\eqref{eq:mbar_weights}
	and~\eqref{eq:mbar} give $f(\beta)$ and $\overline{\mathcal{O}}^W(\beta)$ at any
	inverse temperature $\beta$.
	
	\subsection{Connection to a maximum likelihood principle}
	
	Having heuristically derived the MBAR equations as a reweighting from a mixture
	ensemble, we now show that the reduced free energies $f_k$ that solve
	Eq.~\eqref{eq:mbar} are those determined by a maximum likelihood principle. The
	derivation assumes that all collected samples are uncorrelated. In practice,
	the finite autocorrelation time of METTS is handled by keeping only product
	states well separated along the Markov chain, and by using a block bootstrap
	analysis to obtain reliable error estimates.
	
	In the following derivation, the set of $f_k$ are considered a free parameter, which are fixed by maximizing the probability of assigning each product-state back to the simulation that generated it.
	
	Within the mixture ensemble of Eq.~\eqref{eq:mixed_ensemble}, the joint
	probability that a product state $\alpha$ is drawn from simulation $k$ is
	\begin{equation}
		P(\alpha, k \mid f) = \frac{R_k}{R}\, p_\alpha(\beta^\star_k)\, e^{f_k},
	\end{equation}
	Summing over the label gives the marginal probability of the state, $P(\alpha \mid f) = \sum_{k} P(\alpha, k \mid f) = \pi_\alpha$, which is the mixture distribution of Eq.~\eqref{eq:mixed_ensemble}. By Bayes'
	theorem, the probability that a given state $\alpha$ is assigned to simulation $k$ is then
	\begin{equation}
		P(k \mid \alpha, f) = \frac{P(\alpha, k \mid f)}{P(\alpha \mid f)}
		= \frac{R_k\, p_\alpha(\beta^\star_k)\, e^{f_k}}
		{\sum_{m=1}^{M} R_m\, p_\alpha(\beta^\star_m)\, e^{f_m}}
		\label{eq:label_posterior}
	\end{equation}
	For each sample we know both the state $\alpha_{r,k}$ and the simulation $k$
	it came from. As the samples are uncorrelated, the probability of assigning
	every sample to its correct simulation is the product of the individual
	assignment probabilities, which defines the likelihood
	\begin{equation}
		L(f) = \prod_{k=1}^{M} \prod_{r=1}^{R_k} P(k \mid \alpha_{r,k}, f).
	\end{equation}
	The best estimate of the free energies is the set $f$ that maximizes $L(f)$, since it makes the observed assignment of states to simulations most probable~\cite{Kong2003}. As $L$ is a product of positive terms, we maximize the log-likelihood with respect to $f$ This is done by deriving $\ln(L)$ with respect to $f_j$  and setting it to zero
	\begin{equation}
		\frac{\partial \ln L}{\partial f_j}
		= R_j - \sum_{k=1}^{M} \sum_{r=1}^{R_k}
		\frac{R_j\, p_{\alpha_{r,k}}(\beta^\star_j)\, e^{f_j}}
		{\sum_{m=1}^{M} R_m\, p_{\alpha_{r,k}}(\beta^\star_m)\, e^{f_m}} = 0 .
	\end{equation}
	Dividing by $R_j e^{f_j}$ yields
	\begin{equation}
		e^{-f_j} = \sum_{k=1}^{M} \sum_{r=1}^{R_k}
		\frac{p_{\alpha_{r,k}}(\beta^\star_j)}
		{\sum_{m=1}^{M} R_m\, p_{\alpha_{r,k}}(\beta^\star_m)\, e^{f_m}} ,
	\end{equation}
	which is precisely Eq.~\eqref{eq:mbar} evaluated at $\beta = \beta^\star_j$.
	
	$P(k\mid\alpha,f)$, and by consequence the likelihood, is invariant under a global shift $f_k \to f_k + c$, so only free-energy differences are determined.
	
	\section{MBAR overlap matrix}
	\label{app:overlap}
	
	To quantify how well the product states sampled at different collapse
	temperatures overlap, we compute the MBAR overlap
	matrix~\cite{Klimovich2015,Mey2020}. In the mixture ensemble of
	Eq.~\eqref{eq:mixed_ensemble}, temperature $\beta^\star_k$ enters with prior
	weight $R_k/R$ and likelihood $P_\alpha(\beta^\star_k)$. The posterior
	probability that a product state $\alpha$ is attributed to temperature
	$\beta^\star_i$ is then given by Eq.~\eqref{eq:label_posterior}. Averaging this posterior over product states distributed at $\beta^\star_j$ defines the overlap matrix
	\begin{equation}
		\mathbb{O}_{i,j} = \sum_\alpha P_\alpha(\beta^\star_j)\, \frac{R_i\, W_\alpha(\beta^\star_i)}{R},
	\end{equation}
	that is, the probability that a product state generated at $\beta^\star_j$ is
	attributed to $\beta^\star_i$. Equivalently, $\mathbb{O}$ can be regarded as
	the transition matrix of a Markov chain on the temperature labels: a product
	state is drawn at $\beta^\star_j$, and its label is then resampled from the
	posterior $P(i \mid \alpha, f)$. Since $\sum_i R_i W_\alpha(\beta^\star_i) = R$ for
	every product state, each column of the overlap matrix is normalized,
	$\sum_i \mathbb{O}_{i,j} = 1$. This Markov chain satisfies detailed balance
	with respect to the stationary distribution $R_j/R$,
	$\mathbb{O}_{i,j}\, R_j = \mathbb{O}_{j,i}\, R_i$. The chain has a spectral gap
	$1 - \lambda_2$, where $\lambda_2$ is the second-largest eigenvalue of
	$\mathbb{O}$, which measures how well connected the set of temperatures are. Multiple eigenvalues equal to one signal effectively disconnected groups of temperatures, between which MBAR free-energy differences become unreliable. For two temperatures, this happens when the distributions at $\beta^\star_i$ and $\beta^\star_j$ have negligible common support, then
	$\mathbb{O}_{i,j} \to 0$ and, by normalization, $\mathbb{O}_{j,j} \to 1$.
	
	In practice, the matrix elements are estimated with the MBAR weights of
	Eq.~\eqref{eq:mbar_weights}, summing over all sampled product states from every
	collapse temperature,
	\begin{equation}
		\mathbb{O}_{i,j} \simeq \frac{R_i}{R^2}\sum_{n=1}^{R} W_n(\beta^\star_j)\, W_n(\beta^\star_i),
	\end{equation}
	so that all samples contribute to every element of $\mathbb{O}$, not only
	those generated at $\beta^\star_j$.
	
	\begin{figure}[t]
		\centering
		\includegraphics{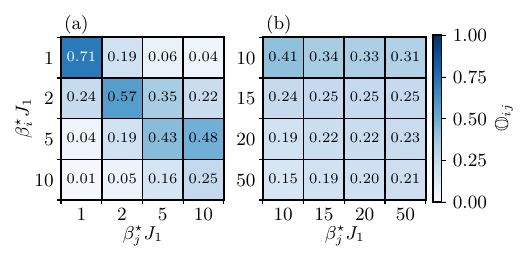}
		\caption{Overlap matrices corresponding to the MBAR reweighting in the two distinction temperature bins for the square lattice Heisenberg AFM model shown in the main text. Panel $(a)$ corresponds to the sampling temperatures $\beta^\star_jJ_1=\{1,2,5,10\}$, while panel $(b)$ corresponds to $\beta^\star_jJ_1=\{10,15,20,50\}$.}
		\label{fig:square_lattice_afm_overlap}
	\end{figure}
	When all collapse temperatures lie well below the finite-size gap $\Delta$, $\beta^\star_k\Delta\gg1$, the METTS obtained from different product states converge to the ground state, and the posterior in Eq.~\eqref{eq:label_posterior} becomes independent of $\alpha$. In this limit, the overlap matrix corresponds to
	\begin{equation}
		\mathbb{O}_{i,j} = \dfrac{R_i}{R}.
	\end{equation}
	
	Figure~\ref{fig:square_lattice_afm_overlap} shows the MBAR overlap matrices for the square-lattice Heisenberg AFM results presented in the main text. Panel~$(a)$ corresponds to the reweighting in the first temperature bin and panel~$(b)$ to the second. In panel~$(a)$, the matrix has an approximately tridiagonal structure, $\mathbb{O}_{i,j}$ is largest between neighboring temperatures and decreases as the temperatures move apart. This structure does not compromise the free-energy estimates, provided that every temperature is connected to every other through a chain of non-negligible overlaps, so that the temperatures cannot be split into disconnected blocks. In terms of the Markov chain on the temperature labels, this condition makes the chain irreducible, which equivalently means that the eigenvalue $1$ of $\mathbb{O}$ is nondegenerate. In each column $j$, the largest element is the diagonal one, $\mathbb{O}_{j,j}$, with the exception of $\beta^\star_j J_1 = 10$. As indicated by the specific heat, $\beta^\star J_1 = 5$ already lies in the low-temperature regime, so the Boltzmann distributions at $\beta^\star J_1 = 5$ and $\beta^\star J_1 = 10$ strongly overlap. A product state generated at $\beta^\star J_1 = 10$ therefore has comparable probabilities at both temperatures, and since more samples were collected at $\beta^\star J_1 = 5$, it is more likely to be attributed to $\beta^\star J_1 = 5$. As a result, the off-diagonal element with $\beta^\star_i J_1 = 5$ and $\beta^\star_j J_1 = 10$ exceeds the diagonal element $\mathbb{O}_{j,j}$. The decay of the overlap matrix with increasing distance between the two temperatures also illustrates why single-temperature reweighting fails.
	
	In contrast, the tridiagonal structure is absent in panel~$(b)$, where the matrix elements have comparable weight across temperatures. This is the low-temperature regime discussed above, in which the probability of a product state is, to a first approximation, independent of $\beta^\star$ within this range. The likelihoods then cancel in the posterior, and the overlap reduces to the fraction of states collected at each temperature, so that all columns are approximately equal. Since the largest number of states was collected at $\beta^\star_m J_1 = 10$, a state is most likely to be attributed to this temperature, and in each column $j$ the largest element is $\mathbb{O}_{m,j}$. Far from signaling a problem, this structure indicates that all temperatures in this bin are strongly connected and there is a unique dominant eigenvalue of the overlap matrix.
	
	\section{Temperature derivatives}
	\label{app:derivatives}
	
	Computing numerical derivatives of noisy data is notoriously difficult
	when the data points are statistically independent. If
	$\langle\hat{\mathcal{O}}\rangle_\beta$ is estimated in independent simulations
	at $\beta$ and $\beta+h$, the statistical errors of the two estimates do
	not cancel in the finite difference
	\begin{equation}
		\partial_\beta\langle\hat{\mathcal{O}}\rangle_\beta\simeq\frac{\overline{\mathcal{O}}_R(\beta+h)-\overline{\mathcal{O}}_R(\beta)}{h},
	\end{equation}
	and the resulting error grows as $1/h$ for $h\to 0$. Reducing the
	discretization error therefore amplifies the statistical noise. An
	alternative is to use a fluctuation--response relation, in the spirit of
	the fluctuation--dissipation theorem, which expresses the temperature
	derivative of an observable through its covariance with the energy. However, in single-$T$ METTS, these require expectation values of operator products such as $\hat{\mathcal{O}}\hat{\mathcal{H}}$ that converge slowly in bond dimension~\cite{Wietek2021}.
	
	We can derive a better expression for the temperature derivative with METTS by differentiating the METTS ensemble average $\langle\hat{\mathcal{O}}\rangle_\beta=\sum_\alpha P_\alpha(\beta)\,\mathcal{O}_\alpha(\beta)$ with respect to $\beta$ (we drop the explicit $\beta$ dependence for brevity),
	\begin{equation}
		\begin{aligned}
			\partial_\beta\langle\hat{\mathcal{O}}\rangle_\beta
			={}& \sum_\alpha \frac{p_\alpha}{\mathcal{Z}}\,
			\partial_\beta\mathcal{O}_\alpha\\
			&+ \sum_\alpha
			\frac{\mathcal{Z}\,\partial_\beta p_\alpha
				- p_\alpha\,\partial_\beta\mathcal{Z}}{\mathcal{Z}^2}\,
			\mathcal{O}_\alpha .
			\label{eq:dO_raw}
		\end{aligned}
	\end{equation}
	The derivatives of the weights follow directly from their definitions,
	\begin{align}
		\partial_\beta p_\alpha  &= -p_\alpha\,\mathcal{H}_\alpha, \\
		\partial_\beta \mathcal{Z}
		&= -\sum_\alpha p_\alpha\,\mathcal{H}_\alpha
		= -\mathcal{Z}\,\langle\hat{\mathcal{H}}\rangle_\beta.
	\end{align}
	Inserting these relations into Eq.~\eqref{eq:dO_raw} and using
	$\sum_\alpha P_\alpha(\mathcal{H}_\alpha-\langle\hat{\mathcal{H}}\rangle_\beta)=0$,
	we obtain
	\begin{equation}
		\begin{aligned}
			\partial_\beta\langle\hat{\mathcal{O}}\rangle_\beta
			=& \sum_\alpha P_\alpha\,\partial_\beta\mathcal{O}_\alpha \\
			&- \sum_\alpha P_\alpha
			\big(\mathcal{O}_\alpha-\langle\hat{\mathcal{O}}\rangle_\beta\big)
			\big(\mathcal{H}_\alpha-\langle\hat{\mathcal{H}}\rangle_\beta\big).
			\label{eq:dO_dbeta}
		\end{aligned}
	\end{equation}
	
	Equation~\eqref{eq:dO_dbeta} circumvents the problem described above.
	The first term contains the derivative of $\mathcal{O}_\alpha(\beta)$
	along the imaginary-time evolution of a single METTS. Unlike the Monte
	Carlo average, this is a smooth function of $\beta$ and can be evaluated
	reliably by finite differences. Statistical fluctuations enter only
	through the second term, the covariance between the observable and the
	energy over the METTS ensemble, which is estimated from the same samples
	and requires no numerical differentiation. In the main text, we use
	Eq.~\eqref{eq:dO_dbeta} with $\hat{\mathcal{O}}=\hat{\mathcal{H}}$ to
	compute the specific heat,
	$C(\beta)=-\beta^2\,\partial_\beta\langle\hat{\mathcal{H}}\rangle_\beta$. We combine Eq.~\eqref{eq:dO_dbeta} with MBAR in order to use all samples collected within a temperature bin. In MBAR, the estimator of the derivative reads
	\begin{equation}
		\begin{aligned}
			\mu_R(\beta)
			={}& \dfrac{1}{R}\sum_{n=1}^{R} W_n(\beta)\,
			\partial_\beta\mathcal{O}_{\alpha_n}(\beta)\\
			&- \dfrac{1}{R}\sum_{n=1}^{R} W_n(\beta)\,
			\tilde{\mathcal{O}}_{\alpha_n}(\beta)\,
			\tilde{\mathcal{H}}_{\alpha_n}(\beta),
			\label{eq:mbar_derivative}
		\end{aligned}
	\end{equation}
	where $\tilde{\mathcal{O}}_{\alpha_n}(\beta)=\mathcal{O}_{\alpha_n}(\beta)
	-\overline{\mathcal{O}}^W(\beta)$, with $\overline{\mathcal{O}}^W(\beta)$ the MBAR
	estimate of $\langle\hat{\mathcal{O}}\rangle_\beta$, and analogously for
	$\tilde{\mathcal{H}}_{\alpha_n}(\beta)$.

	\section{Numerical Benchmarks}
	\label{sec:benchmarks}
	To further test the reliability of the C-METTS method, we compare it with exact diagonalization. We examine the one-dimensional transverse-field Ising model, where an exact solution is obtained via the Jordan-Wigner mapping to free fermions, and  the $J_1-J_2$ triangular lattice Heisenberg model, where the thermodynamics can be unveiled using finite temperature Lanczos.

	\subsection{Transverse Field Ising Model}
	\begin{figure}
		\centering
		\includegraphics{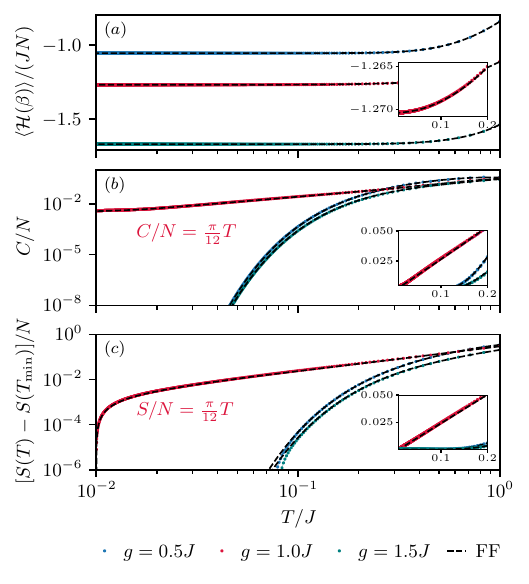}
		\caption{Temperature dependence of the energy $(a)$, specific heat $(b)$ and thermal entropy measured from its value at $T_{\min}=0.01J$ $(c)$ in the transverse field Ising model for different values of the transverse field $g$. The dashed black lines correspond to the exact diagonalization of the corresponding free-fermionic (FF) Hamiltonian, while the remaining data points were obtained using the C-METTS method. $g=1.0J$ corresponds to the quantum critical point at $T=0$. Other parameters: $N=128$, $\chi_{\rm max}=256$, $\varepsilon=10^{-8}$ and $\tau J=0.1$.}
		\label{fig:benchmark_ising_model_transverse_field}
	\end{figure}
	
	\begin{figure*}[t]
		\centering
		\includegraphics{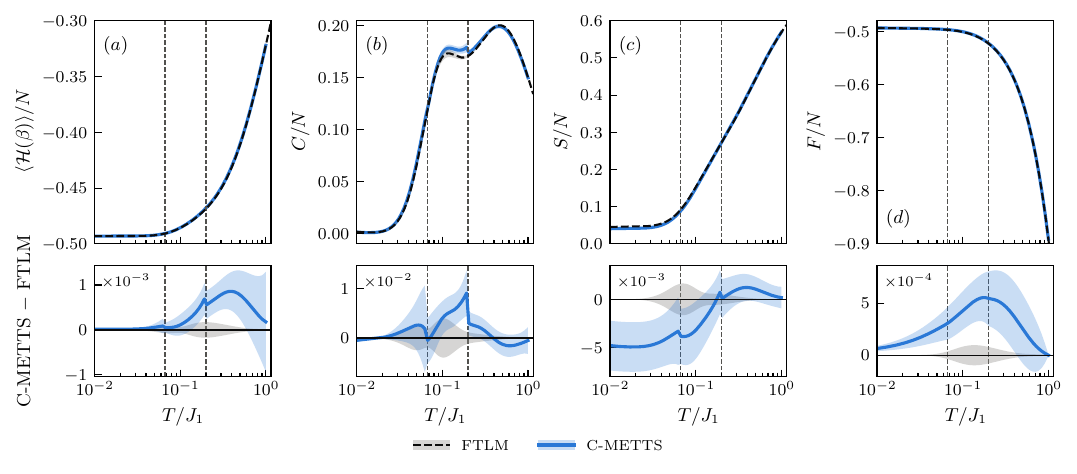}
		\caption{Temperature dependence of the (a) energy, (b) specific heat, (c) thermal entropy, and (d) free energy per site for the triangular-lattice $J_1$--$J_2$ model with $J_2=0.5J_1$ on the 30-site YC5 cluster. Black dashed lines correspond to FTLM calculations obtained from 11 TPQ states, and solid blue lines to C-METTS. The lower panels show the difference between C-METTS and FTLM. Three temperature bins are used, $\beta^\star J_1=\{1,5\}$, $\{5,10,15\}$, and $\{15,20,50\}$; the vertical dashed lines mark the shared sampling temperatures $\beta^\star J_1=5$ and $15$. TDVP parameters: $\chi_{\rm max}=1024$, $\varepsilon=10^{-6}$, $\tau J_1=0.05$ (first bin), $\tau J_1=0.1$ (second bin), and $\tau J_1=0.5$ (third bin).}
		\label{fig:benchmark_FTLM}
	\end{figure*}
	We consider the paradigmatic one-dimensional transverse-field Ising model for a chain of $N$ spins~$1/2$ with open boundary conditions,
	\begin{equation}
		\hat{\mathcal{H}} = -J\sum_{j=1}^{N-1} \sigma^x_{j}\sigma^x_{j+1} - g\sum_{j=1}^{N} \sigma^z_j,
	\end{equation}
	where $\sigma^{x}_j$ and $\sigma^{z}_j$ are Pauli matrices acting on site $j$. Using the Jordan--Wigner transformation~\cite{Jordan1928}, $\sigma^z_j = 1 - 2c^\dagger_j c_j$, maps this model, up to an additive constant, onto the quadratic fermionic Hamiltonian
	\begin{equation}
		\hat{\mathcal{H}} = -J\sum_{j=1}^{N-1} \left( c^\dagger_j c_{j+1} + c^\dagger_j c^\dagger_{j+1} + \text{H.c.} \right) + 2g\sum_{j=1}^{N} c^\dagger_j c_j .
	\end{equation}
	For open boundary conditions this mapping is exact, and the thermodynamics reduces to that of a non-interacting gas of Bogoliubov--de Gennes quasiparticles, with partition function (measured from the ground-state energy)
	\begin{equation}
		\mathcal{Z} = \prod_{\nu=1}^{N} \left(1 + e^{-\beta\xi_\nu} \right),
	\end{equation}
	where $\xi_\nu \geq 0$ are the quasiparticle energies, which we obtain by numerically diagonalizing the corresponding $2N \times 2N$ Bogoliubov--de Gennes matrix. The nature of the quantum critical point is most transparent in the translation-invariant case\footnote{For periodic boundary conditions on the spins, the Jordan--Wigner transformation generates a boundary term that depends on the fermion parity $P = \prod_j \sigma^z_j = (-1)^{\sum_j c^\dagger_j c_j}$. The Hamiltonian then splits into two parity sectors, in which the fermions obey antiperiodic ($P = +1$) and periodic ($P = -1$) boundary conditions, respectively. This subtlety does not arise for the open chain considered here.}, where the quasiparticle dispersion reads $\xi_k = 2\sqrt{J^2 + g^2 - 2Jg\cos k}$. The gap, $\Delta = 2|J - g|$, closes at $g = J$, where the low-energy spectrum becomes a continuum of linearly dispersing modes around $k = 0$, $\xi_k = 4J\,|\sin(k/2)| \simeq 2J|k|$~\cite{Fradkin_2013,Fradkin2021}. For a finite system, there is finite-size gap that scales following $\Delta\propto N^{-1}$.

	In Fig.~\ref{fig:benchmark_ising_model_transverse_field}, we compare the numerical data obtain for the temperature dependence of the energy, specific heat and thermal entropy of the C-METTS method with the exact solution obtained from the single-particle spectrum of the equivalent free-fermion Hamiltonian. C-METTS faithfully reproduces the exact curves, with error bars comparable to the marker size. The C-METTS curves were obtained using a single temperature bin with sampling temperatures $\beta^\star J = \{1, 2, 5, 10, 15, 20, 50, 100\}$. For $g \neq J$, the transverse-field Ising chain is gapped, so the specific heat is exponentially suppressed at temperatures below the energy gap, $C\sim e^{-\Delta/T}$. The point $g = J$ corresponds to the quantum critical point, where a continuum of low-energy excitations exists above the ground state. At $T = 0$, the system is critical and its low-energy physics is described by the (1+1)D Ising conformal field theory~\cite{Fradkin2021}. At finite temperature, this continuum of low-energy modes gives rise to a specific heat and entropy that grow linearly with $T$, with a prefactor fixed by the central charge $c$ of the Ising conformal field theory~\cite{DiFrancesco1997} and velocity $v$ of the gapless excitations, 
	\begin{equation}
		\frac{C}{N} = \dfrac{\pi c}{3 v}T,\quad \frac{S}{N}=  \dfrac{\pi c}{3 v}T,
	\end{equation}
	where in the present case $c=1/2$ and $v=2J$. This behavior is captured by the numerics shown in panels~(b) and~(c). Around $T\sim0.01J$, small deviations from the linear scaling appear because the temperature becomes comparable to the finite-size gap, $\Delta\approx0.024J$ for $N=128$. The drop of $S(T)-S(T_{\min})$ in panel~(c) as $T\to T_{\min}$ is by construction.

	\subsection{$J_1-J_2$ Triangular Lattice Heisenberg Model}
	\begin{figure}
		\centering
		\includegraphics[width=\linewidth]{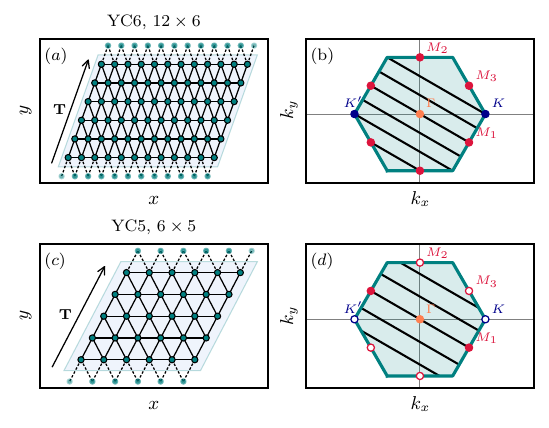}
		\caption{Simulation clusters used in the calculations for the $J_1$--$J_2$ model and the
			corresponding resolved momenta in the first Brillouin zone.
			(a)~YC6 cylinder of size $12 \times 6$ ($N = 72$ sites).
			(b)~Momenta resolved by the YC6 cylinder. The $K$ points are accessible, while the
			broken $C_3$ symmetry renders $M_1$ inequivalent to $M_2$ and $M_3$, which remain
			related by a mirror symmetry.
			(c)~YC5 cylinder with $N = 30$ sites.
			(d)~Momenta resolved by the YC5 cylinder. The $K$ points are not accessible, frustrating
			the $120^\circ$ order, and only $M_1$ is resolved.}
		\label{fig:cluster_simulations}
	\end{figure}
	We consider the spin-$1/2$ $J_1$--$J_2$ Heisenberg model on the triangular lattice,
	\begin{equation}
		\hat{\mathcal{H}} = J_1 \sum_{\langle i,j \rangle} \boldsymbol{S}_i \cdot \boldsymbol{S}_j
		+ J_2 \sum_{\langle\langle i,j \rangle\rangle} \boldsymbol{S}_i \cdot \boldsymbol{S}_j ,
		\label{eq:H_J1J2}
	\end{equation}
	where $\langle i,j\rangle$ and $\langle\langle i,j\rangle\rangle$ denote pairs of nearest and next-nearest neighbors, respectively. We perform the calculation of $30$ site cluster (see Sec.~\ref{sec:finite_temperature_clusters} for the details), which can be tamed with finite temperature Lanczos.
	
	We compute the internal energy, specific heat, thermal entropy, and free energy as functions of temperature using thermal pure quantum (TPQ) states~\cite{Sugiura2012,Sugiura2013}. As in the METTS algorithm, a TPQ state is obtained by imaginary-time evolution of an initial state. In contrast to METTS, however, the initial state is not a product state but a random vector $\ket{r_s} = \sum_\sigma c^s_\sigma \ket{\sigma}$, whose coefficients $c^s_\sigma$ in the computational basis $\{\ket{\sigma}\}$ are independent Gaussian random numbers, and the vector is normalized, $\langle r_s|r_s\rangle=1$, so that $\mathbb{E}[|c^s_\sigma|^2]=1/D$. The canonical TPQ state at inverse temperature $\beta = 1/T$ is
	\begin{equation}
		\ket{\Psi_s(\beta)} = e^{-\beta \hat{\mathcal{H}}/2} \ket{r_s}.
		\label{eq:TPQ}
	\end{equation}
	Thermal expectation values are estimated by averaging over $R_{\rm TPQ}$ TPQ states,
	\begin{equation}
		\langle \hat{\mathcal{O}} \rangle_\beta \simeq
		\frac{\sum_{s=1}^{R_{\rm TPQ}} \bra{\Psi_s(\beta)} \hat{\mathcal{O}} \ket{\Psi_s(\beta)}}
		{\sum_{s=1}^{R_{\rm TPQ}} \langle\Psi_s(\beta)\mid\Psi_s(\beta)\rangle}.
		\label{eq:TPQ_average}
	\end{equation}
	The norm of the TPQ states gives an estimation of the partition function,
	$\mathcal{Z}(\beta) \simeq (D/R_{\rm TPQ}) \sum_{s}\langle\Psi_s(\beta)\mid\Psi_s(\beta)\rangle$, with $D$ the Hilbert space dimension. 
	
	Numerically, the action of $e^{-\beta\hat{\mathcal{H}}/2}$ on $\ket{r_s}$ is evaluated with the Lanczos algorithm. We do $N_{\rm L}$ Lanczos steps starting from $\ket{r_s}$ giving the Ritz values $\varepsilon_j$ and vectors $\ket{\psi_j}$, from which $\bra{r_s} e^{-\beta\hat{\mathcal{H}}} \ket{r_s} \simeq
	\sum_j |\braket{\psi_j}{r_s}|^2 e^{-\beta\varepsilon_j}$ is obtained for all temperatures at once. This is precisely the finite-temperature Lanczos method
	(FTLM)~\cite{Jakli1994}, so the two approaches share the same random sampling. At low temperatures, however, the thermal averages become dominated by a few
	low-lying states, whose stochastic weights $|\braket{\psi_0}{r_s}|^2 \sim 1/D$
	fluctuate strongly, leading to large statistical errors as $T \to 0$. To reliably access
	the low-temperature regime, we therefore employ the orthogonalized FTLM introduced in
	Ref.~\cite{PhysRevResearch.2.013205}, where the ground state $\ket{\psi_0}$ is first converged in a separate Lanczos run and then projected out of each random vector before the second
	Lanczos run. Its contribution to $\mathcal{Z}$ is thus treated exactly, which guarantees the
	correct behavior as $T \to 0$. We use $R_{\rm TPQ}=11$ random vectors and estimate error bars from jackknife analyses over the samples. Our
	implementation is built using the XDiag library~\cite{xdiag1,xdiag2}.
	
	In Fig.~\ref{fig:benchmark_FTLM}, we compare the energy, specific heat, thermal entropy,
	and free energy obtained with C-METTS, using three temperature bins, against the FTLM results for $J_2 = 0.5\,J_1$, which we take as the
	reference. The lower panel of each subfigure shows the absolute difference between
	C-METTS and the reference. Overall, we find good agreement across the full temperature
	range, with absolute deviations per site below $10^{-3}$ for the energy and the free energy and below $5\times10^{-3}$ for the thermal entropy. The largest deviations occur in the specific heat. This is expected, since $C$ is
	obtained from Eq.~\eqref{eq:mbar_derivative}, whose covariance term involves the spread of $\mathcal{H}_\alpha$ over the METTS samples. Being multiplied by $\beta^2$, this estimator is
	considerably more sensitive to both statistical noise and small systematic errors than
	the energy itself. The remaining discrepancies originate from the systematic errors inherent to C-METTS, namely the truncation due to
	the finite bond dimension of the MPS representation and the projection error of the TDVP time evolution, as discussed in Sec.~\ref{sec:imaginary_time_evolution}.

	\begin{figure*}
		\centering
		\includegraphics{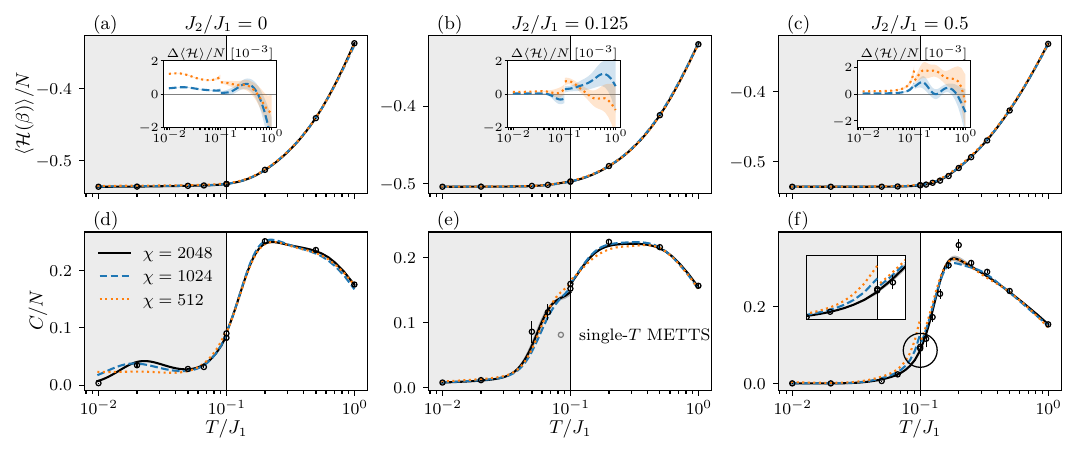}
		\caption{Temperature dependence of the energy [panels (a)--(c)] and the specific heat [panels (d)--(f)] for different bond dimensions and the three values of $J_2/J_1$ considered in this work. Solid black lines correspond to $\chi_{\max} = 2048$, dashed blue lines to $\chi_{\max} = 1024$, and dotted orange lines to $\chi_{\max} = 512$. C-METTS combines two temperature bins, with sampling temperatures $\beta^\star J_1 = \{1, 2, 5, 10\}$ (white background) and $\beta^\star J_1 = \{10, 15, 20, 50\}$ (grey background). For $J_2/J_1 = 0.5$, the high-temperature bin additionally includes $\beta^\star J_1 = \{3, 4, 6, 7, 8, 9\}$. Other parameters: $\varepsilon = 10^{-6}$, and $\tau J_1 = 0.1$ (first bin) or $\tau J_1 = 0.5$ (second bin).}
		\label{fig:bond_dimension_dependence}
	\end{figure*}

	\section{Simulation clusters for the triangular lattice}
	\label{sec:finite_temperature_clusters}
	
	Figure~\ref{fig:cluster_simulations} shows the clusters used in our simulations of the triangular lattice. Panel~(a) shows the YC6 cylinder of size $12 \times 6$, and panel~(b) the momenta resolved by this geometry within the first Brillouin zone. The cylindrical geometry explicitly breaks the $C_3$ rotation symmetry of the lattice, thus,
	the three $M$ points are no longer equivalent. $M_2$ and $M_3$ remain related by a mirror symmetry, whereas $M_1$ is distinct.
	
	Panels~(c) and~(d) show the lattice used in the FTLM calculations. This corresponds to the $30$-site cluster in the YC5 geometry. In this cluster, as the circumference of the cylinder is not a multiple of three
	the $K$ points are not among the allowed momenta, so the $120^\circ$ order is incompatible with the boundary conditions and therefore frustrated. Of the three $M$ points, only $M_1$ is resolved.

	\section{Imaginary Time-evolution Algorithm}
	\label{sec:imaginary_time_evolution}
	
	The computational bottleneck of the METTS algorithm is the generation of the METTS state itself via the imaginary time-evolution from a product state. We implement this evolution using TDVP~\cite{PhysRevLett.107.070601}, which handles long-range interactions more naturally than Time-Evolving Block Decimation (TEBD)~\cite{PhysRevLett.91.147902,PhysRevLett.93.040502,PhysRevLett.98.070201} by avoiding the overhead of swap gates. To accurately calculate the METTS state, we use a similar strategy as Ref.~\cite{Wietek2021}: first, to address the projection error inherent in single-site TDVP when starting from a product state, we initialize the evolution using a global subspace expansion~\cite{PhysRevB.102.094315}, this is followed by two-site TDVP to dynamically increase the bond dimension, switching to one-site TDVP only once the maximum bond dimension is saturated.
	
	In our implementation, we exploit the conservation of $S^z_{\rm tot}$ during the imaginary-time evolution of each METTS. To sample product states with different $S^z_{\rm tot}$, we use the global SU(2) symmetry of the Heisenberg Hamiltonian when collapsing, as each METTS is collapsed onto the $X$ basis, and the resulting product state is reinterpreted as a $Z$-basis state by a global spin rotation. The next evolution therefore again conserves $S^z_{\rm tot}$, while successive product states can lie in different $S^z_{\rm tot}$ sectors, which makes the Markov chain ergodic.
	
	To balance accuracy and efficiency, we adapt the integration parameters depending on the temperature regime. At small $\beta J_1$, we use a reduced time step to refine the temperature grid resolution. However, since a smaller time step accumulates more truncation errors, the truncation cutoff $\varepsilon$ must be decreased accordingly. Neglecting these errors can lead to discontinuities between datasets collected in different temperature bins, since each bin inherits a different systematic error.

	\section{Convergence with bond dimension and choice of sampling temperatures}
	\begin{figure*}[t]
		\centering
		\includegraphics{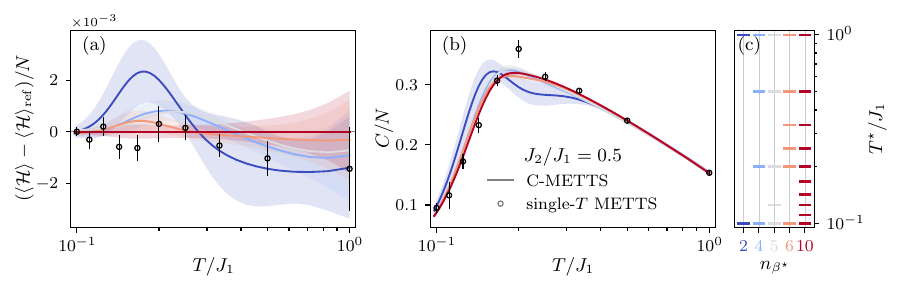}
		\caption{Temperature dependence of the energy (a) and the specific heat (b) obtained from C-METTS with different sets of sampling temperatures, for $J_2/J_1 = 0.5$. The sampling temperatures in each set are indicated in panel (c). In (a), the reference energy corresponds to the bin with $10$ temperatures. Other parameters: $\chi_{\max} = 2048$, $\varepsilon = 10^{-6}$, and $\tau J_1 = 0.1$.}
		\label{fig:different_mbar_blocks}
	\end{figure*}
	For completeness, we examine how the thermodynamic curves shown in the main text for the $J_1$--$J_2$ triangular-lattice Heisenberg model on the $12\times6$ YC6 cylinder depend on the MPS bond dimension $\chi$. Figure~\ref{fig:bond_dimension_dependence} compares the temperature dependence of the energy and the specific heat for the three values of $J_2$ considered in this work ($J_2/J_1 = 0$, $0.125$, and $0.5$).
	
	The energy curves are qualitatively identical for all bond dimensions, with differences of order $10^{-3}$. The specific heat is far more sensitive to $\chi$, and there we identify two distinct effects. First, low-temperature features are properly resolved only at larger bond dimensions. For instance, in panel~(d), $C$ approaches zero as $T \rightarrow 0$ for $\chi_{\max} = 2048$, whereas it saturates at a finite residual value for $\chi_{\max} = 512$. Second, the reweighted curves from the two temperature bins do not coincide at their shared sampling temperature. This mismatch arises because the two bins use different time steps $\tau$, so the systematic error from the finite bond dimension differs between them. The effect is most apparent in panel~(f), where the curves from the low- and high-temperature bins converge toward each other as the bond dimension increases.
	
	Finally, we assess how sensitive the results are to the choice of sampling temperatures included in the reweighting. Figure~\ref{fig:different_mbar_blocks} shows this for $J_2/J_1 = 0.5$. The energy is largely insensitive to the set of sampling temperatures, all reweighted curves closely follow the one obtained with the largest set. The specific heat, in contrast, depends through Eq.~\eqref{eq:mbar_derivative} on the energy covariance over the METTS samples and is therefore much more sensitive to limited statistics. As a result, it depends more strongly on the number of sampling temperatures used. This also explains the difference between C-METTS and single-$T$ METTS near the specific-heat peak, where at $\beta^\star J_1=5$ the single-$T$ estimate lies $3\sigma$ above the C-METTS estimate: MBAR estimates the energy covariance from the samples of all sampling temperatures, whereas the single-$T$ estimate relies on the limited statistics of a single chain. However, for the curves using fewer sampling temperatures, the overlap matrices reveal poor overlap between samples from neighboring sampling temperatures. These results are unreliable, and intermediate sampling temperatures are needed for a correct estimate.

	\bibliography{bib}